\documentclass[onecolumn,letterpaper]{ibmresearch}

\usepackage{amsmath,amssymb,amsthm}
\usepackage{graphicx}
\usepackage{bm}
\usepackage[textsize=tiny]{todonotes}

\usepackage{polyglossia}
\setdefaultlanguage[variant=british]{english}

\usepackage{csquotes}
\usepackage{enumitem}
\usepackage{placeins}
\usepackage{caption}
\usepackage[
  style=nature,
  maxcitenames=2,
  maxbibnames=10,
  backend=biber,
  autocite=superscript,
  urldate=long,
  ]{biblatex}

\DeclareFieldFormat{urldate}{\mkbibparens{\bibstring{urlseen}\space#1}}
\AtBeginBibliography{\RaggedRight}

\author[*,1]{Jannis Born}
\author[*,1]{Patrick Ruch}
\author[1]{Joris Schaller}
\author[1]{Moshiko Raboh}
\author[1,2]{Federico Zipoli}
\author[1]{Julian Schuhmacher}
\author[1]{Dimitrios Christofidellis}
\author[1,2]{Mara Graziani}
\author[1]{Alberto Baiardi}
\author[1]{Stefano Barison}
\author[1]{Marvin Alberts}
\author[1]{Alex Golts}
\author[1]{Yoel Shoshan}
\author[1]{Vadim Ratner}
\author[1]{Antonio Foncubierta-Rodriguez}
\author[1]{Doriela Grabocka}
\author[1]{Anna van Elst}
\author[1]{Francesco Tacchino}
\author[1]{Frank Hongliang Chi}
\author[1]{Efrat Hexter}
\author[1]{May Hamri}
\author[1]{Bibek Pokharel}
\author[1]{Petar Jurcevic}
\author[3]{Danil Kaliakin}
\author[3]{Akhil Shajan}
\author[3]{Fangchun Liang}
\author[3]{Kenneth Merz}
\author[1]{Ivano Tavernelli}
\author[1,2]{Teodoro Laino}
\author[1]{Matteo Manica}

\affiliation{1}{IBM Research}
\affiliation{2}{NCCR Catalysis, Switzerland}
\affiliation{3}{Cleveland Clinic, United States}

\correspondingauthor{\{jab,ruc,tte\}}{zurich.ibm.com}

\title{AI-enhanced sampling efficiency in sample-based quantum diagonalization for Hamiltonian simulations demonstrated on a large-scale molecule dataset
}

\date{\today}

\begin{document}

\justifying

\begin{abstract}
Strongly correlated molecules, such as transition-metal complexes, remain a core challenge for computational chemistry, often pushing classical electronic-structure methods beyond their practical limits. 
Quantum-centric supercomputing approaches such as sample-based quantum diagonalization (SQD) offer a promising alternative by combining quantum-generated samples with classical diagonalization in a recovered electronic subspace.
Here, we introduce AI-based configuration recovery methods that learn to reconstruct electronic configurations from noisy quantum samples. To benchmark configuration recovery methods at unprecedented scale, we assemble the largest SQD study to date, comprising 760 molecules from 16 chemical families spanning 10-60 spatial orbitals (20-120 qubits) and two quantum circuit ansätze, LUCJ and SqDRIFT. The resulting benchmark encompasses 1.14 million quantum circuits, 224 hours of quantum hardware execution, and 2.3 billion samples collected on an IBM Heron r3 processor.

Our results show that the advantage of AI-driven configuration recovery grows with system size, yielding increasingly accurate ground-state energies for larger problems.
For selected molecules studied with SqDRIFT, the proposed methods achieve a roughly $2\times$ improvement in sampling efficiency over state-of-the-art configuration recovery approaches under direct diagonalization of recovered determinants.
Scaling experiments on the 303-atom Trp-cage miniprotein demonstrate that AI-driven recovery lowers variational fragment energies up to 50mHa which translate into lower conformer energies.
These results establish AI-enhanced configuration recovery as a practical route to improve SQD accuracy while reducing sampling needs, extending the applicability of quantum-centric workflows to increasingly challenging electronic-structure problems.
\end{abstract}

\maketitle
\section*{Main}

Sample-based quantum diagonalization (SQD) is a hybrid quantum-classical algorithm for approximating ground states of quantum many-body Hamiltonians on near-term quantum devices~\autocite{kanno_quantum-selected_2026,sugisaki2025hamiltonian,mikkelsen2025quantum,raisuddin2025promise,robledo-moreno_chemistry_2025,piccinelli_quantum_2025}. 
In a quantum-centric supercomputing workflow, SQD uses a quantum circuit to sample the most relevant basis states of the system, projects the Hamiltonian onto the subspace spanned by those states, and diagonalizes it with specialized classical solvers. 
Errors of near-term quantum devices affect only the quality of the sampled subspace and not the variational bound on the ground-state energy, giving SQD an inherent robustness to hardware noise. SQD is particularly appealing for quantum chemistry, where treating strongly correlated electron systems, such as in transition-metal clusters or open-shell molecules, requires multireference methods that capture contributions from an exponentially large configuration space. 
Where a full configuration interaction (FCI) calculation is computationally not feasible, classical selected configuration interaction (SCI) algorithms such as CIPSI~\autocite{huron_iterative_1973}, ASCI~\autocite{tubman_deterministic_2016}, and HCI~\autocite{holmes2016heatbath} recover the bulk of electron correlation by iteratively selecting important Slater determinants, but face combinatorial limits on subspace size, which may be partially addressed by quantum sampling approaches. This is where quantum-selected configuration interaction (QSCI) leverages SQD for efficient sampling of Slater determinants for projection of the molecular Hamiltonian.

\begin{figure}[h!]
    \centering
    \includegraphics[width=\linewidth]{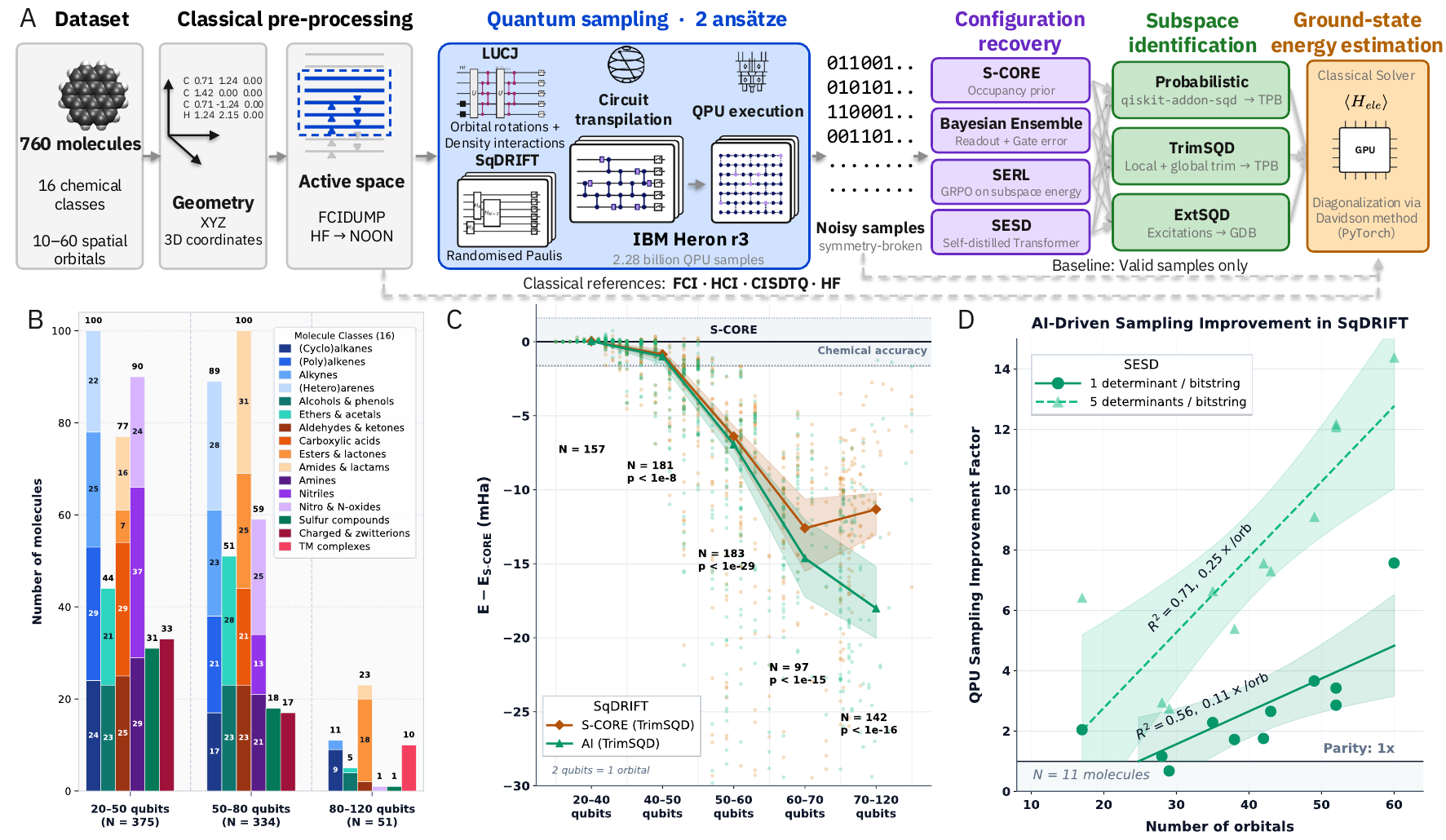}
    \caption{
    \textbf{Demonstration of AI-enhanced sampling efficiency in SQD through a large-scale molecule dataset.}
    \textbf{A: Quantum-centric supercomputing workflow for SQD of molecular Hamiltonians.}
    Molecular geometries are converted into active-space Hamiltonians, sampled on an IBM Heron r3 processor using LUCJ and SqDRIFT circuits, and processed by alternative configuration-recovery and subspace-identification methods before GPU-accelerated Davidson diagonalization.
    Each QPU run measured $1.5$\,M samples, totaling $224$ hours of QPU runtime.
    \textbf{B: Molecule dataset overview.}
    $760$ molecules from $16$ chemical classes including complex coordination chemistry (transition-metal complexes, TM) form a rich, heterogeneous dataset with many active spaces requiring more qubits than amenable to classical simulation.
    \textbf{C: AI-assisted configuration recovery.}
    Ground-state energy improvement (mHa) relative to S-CORE across SqDRIFT runs of all $760$ molecules.
    AI-assisted configuration recovery via our proposed subspace energy self-distillation (SESD) yields comparable energies for small systems but consistently outperforms S-CORE as system size grows.
    The lines show the median per system complexity group (qubit count).
    Confidence intervals show the $95\,\%$ bootstrap confidence interval of the median ($2{,}000$ resamples), and $p$ values indicate significance in a one-sided Wilcoxon signed-rank test.
    For visual clarity, individual points with improvements $>30$\,mHa are not shown.
    \textbf{D: Sampling efficiency improvement enabled by AI-assisted configuration recovery.}
    QPU sampling improvement factor obtained with SESD relative to S-CORE for a representative set of $N=11$ SqDRIFT systems, shown as a function of active-space size. 
    When SESD corrects corrupted determinants one-to-one (solid line), a significant reduction in QPU samples allows one to obtain the same energy, a trend that amplifies with system size.
    Correcting corrupted samples one-to-many further improves the sampling efficiency (dashed line).
    Improvement factors increase with the number of spatial orbitals, indicating that AI-assisted configuration recovery becomes increasingly sample-efficient for larger electronic-structure problems. 
    }
    \label{fig:schema}
\end{figure}

SQD has been demonstrated across a wide range of applications at increasing scale. In quantum chemistry, it has been applied to molecular dissociation curves and iron-sulfur clusters using circuits up to 77 qubits~\autocite{robledo-moreno_chemistry_2025,shirakawa2026closedloop}, to Hamiltonian simulation-based sampling of oligoacenes and carbyne molecules~\autocite{sugisaki2025hamiltonian}, and to polycyclic aromatic hydrocarbons via SqDRIFT, an ansatz variant with provable convergence guarantees for molecular Hamiltonians~\autocite{piccinelli_quantum_2025}. The framework has been extended to strongly correlated impurity models through sample-based Krylov quantum diagonalization~\autocite{yu_quantum-centric_2025}, and to large-scale systems via quantum embedding, enabling simulation of protein-ligand complexes of up to 12,635 atoms~\autocite{merz_crossing_2026} and tritium binding in molten-salt clusters~\autocite{das_quantum_2026}. SQD has also supported experimental discovery, providing the multireference characterization of a molecule with half-Möbius topology~\autocite{roncevic_molecule_2026}. Efficient classical frameworks for subspace construction and diagonalization further underpin these applications~\autocite{nation_generalized_2026}.

Two key open challenges of SQD are \emph{sampling efficiency} and \emph{scalability}. 
As sampling proceeds, the circuit increasingly re-selects already-seen configurations, so the subspace grows slowly and energetically important determinants are found with diminishing efficiency~\autocite{robledo-moreno_chemistry_2025,reinholdt_critical_2025}. The resulting CI expansions may be less compact than those generated by classical SCI methods~\autocite{huron_iterative_1973,tubman_deterministic_2016,holmes2016heatbath,reinholdt_critical_2025}, providing an incentive to explore computational methods to help create high-quality subspaces. 
Strategies to address this include Krylov-based subspace generation~\autocite{yu_quantum-centric_2025,piccinelli_quantum_2025} and Hamiltonian simulation-based sampling~\autocite{sugisaki2025hamiltonian}. 
A complementary \emph{post hoc} approach is \emph{configuration recovery}, which corrects sampled bitstrings before diagonalization~\autocite{robledo-moreno_chemistry_2025}. 
As circuit depths grow with system size, noise increasingly corrupts the samples, making the choice of configuration recovery method ever more critical. 
Beyond the initially proposed occupancy-prior-based self-consistent configuration recovery (S-CORE)~\autocite{robledo-moreno_chemistry_2025}, variants have been developed~\autocite{merz_crossing_2026,barison_quantum-centric_2025}, including machine learning approaches~\autocite{patra_accelerated_2026,zeni_enhancing_2026}, but their benefits, scalability and sampling efficiency have not been explored for a large number of molecular systems.
To date, SQD performance remains strongly dependent on the molecular system, quantum sampling and classical post-processing~\autocite{raisuddin2025promise}. 

Here, we systematically benchmark quantum sampling and evaluate four configuration recovery techniques coupled with three subspace identification schemes on two complementary ansätze, local unitary cluster Jastrow (LUCJ~\autocite{motta_bridging_2023}) and SqDRIFT~\autocite{piccinelli_quantum_2025} (\autoref{fig:schema}\textbf{A}). 
Our 1,520 QPU experiments span 760 molecules from 16 chemical families represented with 10--60 spatial orbitals and 20--120 qubits (\autoref{fig:schema}\textbf{B}). 
We introduce two energy-guided learning approaches, subspace energy reinforcement learning (SERL) and subspace energy self-distillation (SESD).
Benchmarking them against S-CORE and a Bayesian ensemble shows increasing improvement in electronic ground-state energies as system complexity grows (\autoref{fig:schema}\textbf{C}) obtained by reaching into deeper corners of the Hilbert space.
We systematically ablate three subspace identification schemes (probabilistic subsampling~\autocite{robledo-moreno_chemistry_2025}, TrimSQD~\autocite{merz_crossing_2026} and ExtSQD~\autocite{barison_quantum-centric_2025})
and find that diagonalizing in a general determinant basis
(GDB) yields lower energies than the conventional tensor-product basis (TPB).
Notably, our advances substantially reduce sampling requirements (particularly for larger active spaces) and translate into an approximately two-fold reduction in QPU samples needed to reach the same energy (\autoref{fig:schema}\textbf{D}).


\section*{Results}

\begin{figure}[!ht]
    \centering
    \includegraphics[width=\linewidth]{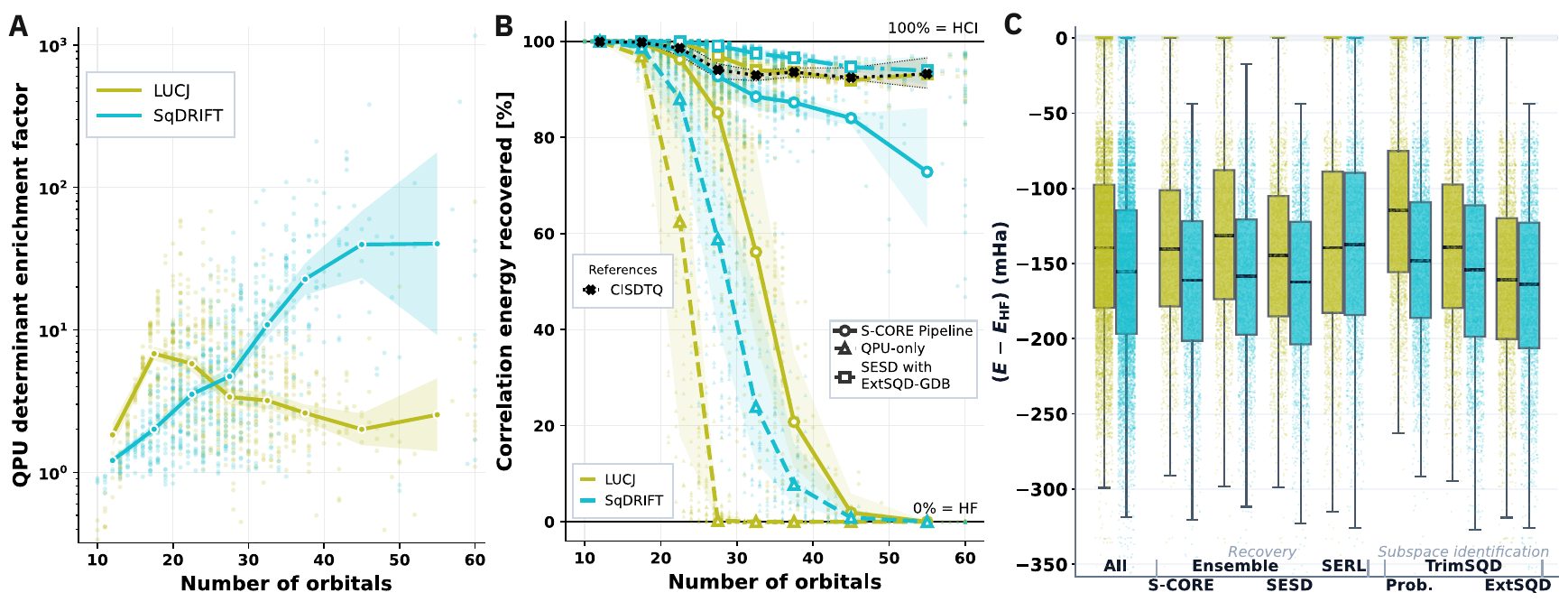}
    \caption{
    \textbf{Quantum ansatz comparison (LUCJ versus SqDRIFT) across all 760 benchmarked molecules.}
    \textbf{A}: The \textit{determinant enrichment factor} measures the quality of the QPU run by the ratio of unique observed determinants to a random-sampling baseline.
    The trend lines show averages of $8$ orbital buckets binned in steps of $5$ up to $40$ orbitals and in steps of $10$ thereafter. 
    Bands show the interquartile range.
    Three LUCJ points for $60$ orbitals are excluded because no valid sample was obtained and six SqDRIFT points for $50$--$60$ orbitals are excluded because their enrichment exceeded $10^3$ (max. value $5.6\cdot 10^4$)
    \textbf{B}:
    Ground-state energy improvement relative to the Hartree--Fock energy in percentage ($0\,\%$=HF, $100\,\%$=HCI). 
    The trend lines and confidence intervals follow the procedure in \textbf{A}.
    The two dashed lines show energy from valid QPU samples, i.e., without running configuration recovery.
    The two solid lines refer to S-CORE with probabilistic subsampling.
    The two dot-dashed lines refer to SESD with ExtSQD in GDB, our best AI-assisted SQD setting.
    \textbf{C}: Energy improvement relative to Hartree--Fock for both ansätze across recovery and subspace identification (SI) scheme across all $760$ molecules.
    Every recovery bar contains samples pooled across all subspace identification methods and vice versa. 
    \textit{All} contains all pooled measurements.
    }
    \label{fig:lucj_sqdrift}
\end{figure}

We first compare the quality of the quantum samples obtained from LUCJ and SqDRIFT across all 760 molecules (\autoref{fig:lucj_sqdrift}). 
Both ansätze exhibit a substantially higher \textit{determinant enrichment factor} (DEF, cf.~\hyperref[sec:enrichment]{Methods})
relative to uniform random sampling, but exhibit markedly different scaling~(\autoref{fig:lucj_sqdrift}\textbf{A}). 
LUCJ enrichment peaks around 40 qubits before declining, whereas SqDRIFT enrichment increases consistently with system complexity. 
The initial LUCJ advantage is due to roughly threefold lower two-qubit gate depth for small systems (\autoref{fig:si_depth}\textbf{B}).
This challenges the generality of previously reported limitations of QSCI~\autocite{reinholdt_critical_2025}:
While~\textcite{reinholdt_critical_2025} reported a noise-free LUCJ for N$_2$ exhibiting a DEF of $\sim3.8$, we find values of $4.3$ for noisy LUCJ and $22.7$ for noisy SqDRIFT on a 74-qubit system with a nearly identical fraction of particle-valid bitstrings (details in~\hyperref[sec:si_reinholdt]{Supplementary Information}).
Across nine systems which are comparable in physical space to N$_2$, nearly all particle-valid QPU samples are distinct (median LUCJ $98\%$, SqDRIFT $99.8\%$) suggesting that the dominant loss is not repeated sampling but particle-number leakage.
Notably, higher determinant enrichment does not necessarily translate into better energies.
Despite LUCJ's advantage at small systems, recovered correlation energy was consistently below SqDRIFT's across all systems (\autoref{fig:lucj_sqdrift}\textbf{B}). 
Without configuration recovery, LUCJ captures progressively less correlation energy as system size grows, whereas SqDRIFT avoids a collapse to the Hartree--Fock energy even for large systems.

\begin{figure}[!ht]
    \centering
    \includegraphics[width=0.95\linewidth]{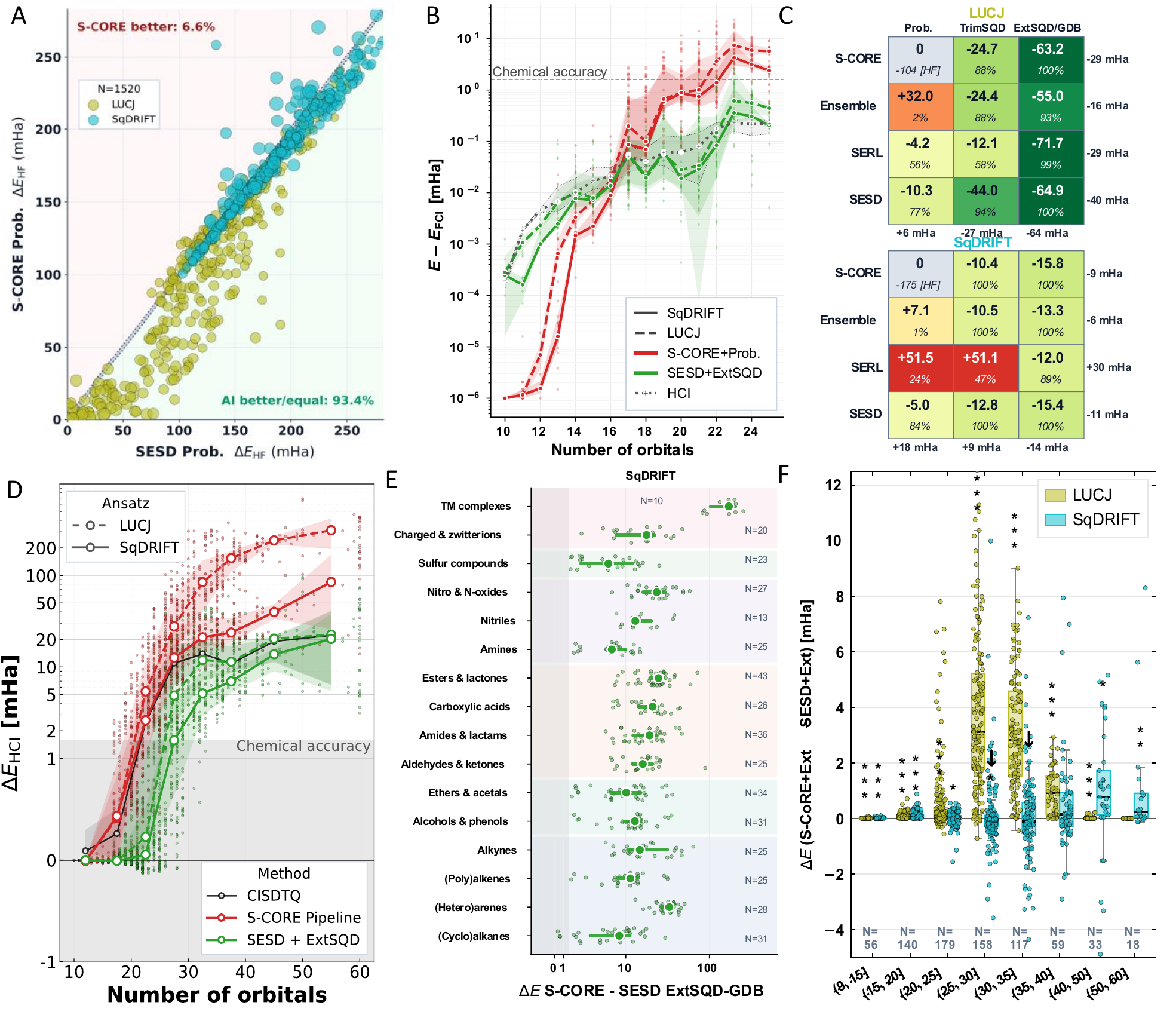}
    \vspace{-2mm}
    \caption{
    \textbf{Configuration recovery and subspace identification (SI) across the 760-molecule benchmark.}
    \textbf{A}: Paired energies relative to HF for SESD and the S-CORE pipeline, for both ansätze ($N=1{,}520$ ansatz--molecule pairs).
    Points within $1.6$\,mHa of equality are omitted for clarity but retained in the annotated percentages; marker size scales with the number of orbitals.
    \textbf{B}: Ground-state energy error relative to a full CI (FCI) for $N=340$ systems with 10--25 orbitals.
    Curves show the median at each orbital count and bands the interquartile range for S-CORE pipeline, SESD with ExtSQD-GDB, and HCI; 93 errors below $10^{-6}$\,mHa are not shown.
    \textbf{C}: Recovery (rows) and subspace-identification (columns) combinations for the $385$ molecules with more than 25 orbitals.
    Cells report the median paired energy difference from the S-CORE pipeline and the percentage of molecules that improve on this per-ansatz reference; marginal cells average across rows or columns.
    The S-CORE row shows the average improvement over the HF energy.    
    \textbf{D}: Comparison of ground-state energy obtained via SQD against variational heat-bath CI~\autocite{holmes2016heatbath}. 
    The lines and their bands show median and interquartile ranges over 8 orbital buckets binned in steps of 5 up to 40 orbitals and steps of 10 thereafter.
    \textbf{E}: SqDRIFT energy gain of SESD recovery with ExtSQD-GDB over the S-CORE pipeline, stratified by chemical class for the $>25$-orbital-molecules as in \textbf{C}; dots are molecules and bars show the median and interquartile range.
    \textbf{F}: Residual gain of SESD over S-CORE when both use ExtSQD-GDB, grouped by orbital count and ansatz.
    Boxes and points show the molecular distributions; stars denote significance level in two-sided one-sample Wilcoxon signed-rank tests with Benjamini--Hochberg correction across bins and ansätze.
    The subspace dimension is bounded by $10{,}017{,}225$ across all plots.
    }
    \label{fig:maingrid}
\end{figure}

The S-CORE pipeline~\autocite{robledo-moreno_chemistry_2025}(i.e., self-consistent configuration recovery followed by probabilistic subsampling and diagonalization in TPB) recovers much of the missing correlation energy for both ansätze.
By comparison, our strongest identified post-processing scheme, using SESD for configuration recovery followed by ExtSQD-based subspace identification on SqDRIFT bitstrings strongly improves the results, approaching the HCI reference and consistently outperforming a classical CISDTQ~\autocite{shavitt1998history}($p<10^{-3}$ for each of the $8$ orbital buckets in a two-sided Wilcoxon signed-rank test with Holm correction).
The improvement was particularly pronounced for 50--70-qubit systems with a difference of $9.7$\,mHa corresponding to $4.8\,\%$ of the gap between Hartree--Fock energy and an upper bound on the exact energy of a fixed-budget variational heat-bath CI (HCI)\autocite{holmes2016heatbath}.
The systematic advantage for SqDRIFT persists across all four recovery and three subspace-identification  (SI) strategies ($p<10^{-9}$ in Holm-corrected two-sided Wilcoxon signed-rank test) highlighting that the choice of quantum ansatz remains consequential even after classical post-processing (\autoref{fig:lucj_sqdrift}\textbf{C}).
S-CORE benefits most with a $7.2$\,mHa average $E - E_\textrm{HF}$ improvement followed by the Bayesian Ensemble ($E - E_{\textrm{HF}} = 3.6$\,mHa).
ExtSQD with SqDRIFT reaches the lowest overall energy ($E - E_\textrm{HF} = -164.94$\,mHa on average).
For example, with $4.2\%$ of the valid determinant space we achieve near-exact energies (0.02\,mHa above FCI) on five challenging systems, underlining that QSCI can identify compact, near-exact subspaces (details in~\hyperref[sec:si_reinholdt]{Supplementary Information}).
Next, we disentangle the effects of configuration recovery and subspace identification on ground-state energies (\autoref{fig:maingrid}). 
Our two learning approaches leverage subspace energies and differentiable subset sampling~\autocite{xie2019reparameterizable, wijk2025differentiable} to correct noisy measurements to spin-valid determinants. 
While SERL optimizes a scalar subspace-energy reward through group-relative policy optimization (GRPO), SESD uses configuration interaction (CI) coefficients to derive a dense training signal from energy-informed pseudo-labels via self-supervised learning.
Replacing S-CORE with SESD under conventional probabilistic SI improves or preserves the energy in $93\,\%$ of the $N=1,520$ QPU runs (\autoref{fig:maingrid}\textbf{A}) and is consistent across both ansätze ($93\,\%$ and $93.7\,\%$). 
Considering only systems above 25 orbitals, we see an improvement in $72\,\%$ of the cases.

For smaller active spaces (where FCI is feasible) all recovery and SI techniques initially recover the exact solution within chemical accuracy; however, beyond 20 orbitals the S-CORE pipeline with single-iteration recovery fails to do so while SESD combined with ExtSQD remains within chemical accuracy of the FCI solution (\autoref{fig:maingrid}\textbf{B}).
Indeed, when comparing to the classical HCI reference for larger systems,~\autoref{fig:maingrid}\textbf{D} reveals that energies of SESD-ExtSQD are consistently better than the S-CORE pipeline and the CISDTQ baseline, but worse than HCI within a 20\,mHa window.
\autoref{fig:maingrid}\textbf{C} visualizes the main results from all recovery and SI techniques in aggregated form.
A repeated-measures ANOVA showed that, across both ansätze, SESD significantly improved ground-state energies relative to S-CORE, reducing them by $12.5$\,mHa for LUCJ ($p<10^{-44}$) and $2.69$\,mHa for SqDRIFT ($p<10^{-23}$) after Holm correction. 
In contrast, the Bayesian ensemble significantly deteriorated performance relative to S-CORE for both LUCJ ($+16.7$\,mHa, $p<10^{-47}$) and SqDRIFT ($+5.09$\,mHa, $p<10^{-29}$).
We further report in~\autoref{fig:ext_maingrid} the performance of each recovery and subspace identification method as a function of orbitals. 
This shows that probabilistic subsampling performs poorly compared to the other SI methods, particularly for SERL.
TrimSQD subsampling improves the results, but excitation-based expansion in a general determinant basis (ExtSQD-GDB) achieves substantially lower energies across both ansätze. 
The superiority of SqDRIFT over LUCJ is retained throughout, including ExtSQD (\autoref{fig:ext_maingrid} right column).
Notably, for $N=468$ ($62\,\%$) molecules, the SQD energies matched the HCI result within chemical accuracy.
Improvements were observed in $39.7\,\%$ of the $18{,}240$ runs, between $20$ and $66$ qubits, predominantly with SqDRIFT ansatz ($53\,\%$), SESD ($27\,\%$) recovery and ExtSQD in GDB ($42\,\%$). 
The largest improvement was $0.18$\,mHa in a 44-qubit amine (\texttt{NC1CCCC1}) by SERL in LUCJ with ExtSQD and the most complex matched system was a $33$-orbital sulfide by SESD in SqDRIFT with ExtSQD.

For systems above 25 orbitals, ExtSQD in GDB outperforms probabilistic subsampling with diagonalization in TPB in \textit{every} molecule (for both S-CORE and SESD recovery, see~\autoref{fig:si_gdb_tpb}). 
The median gains over the S-CORE pipeline reach approximately $65$\,mHa for LUCJ and $15$\,mHa for SqDRIFT (\autoref{fig:maingrid}\textbf{C},\textbf{D}). 
Importantly, SESD retains statistically significant advantages over S-CORE in almost all orbital ranges even when both use ExtSQD-GDB (\autoref{fig:maingrid}\textbf{F}). 
When stratifying by chemical class, it becomes evident that the improvements are consistent across all tested chemistry families, highlighting the generality of our approach (cf.~\autoref{fig:maingrid}\textbf{E} for SESD-ExtSQD and~\autoref{fig:si_perf_chemistry_classes} for all recovery-SI-combinations).
Thus, learned configuration recovery and subspace identification provide complementary improvements, with their effectiveness depending on their combination.

\begin{figure}[!ht]
    \centering
    \includegraphics[width=0.95\linewidth]{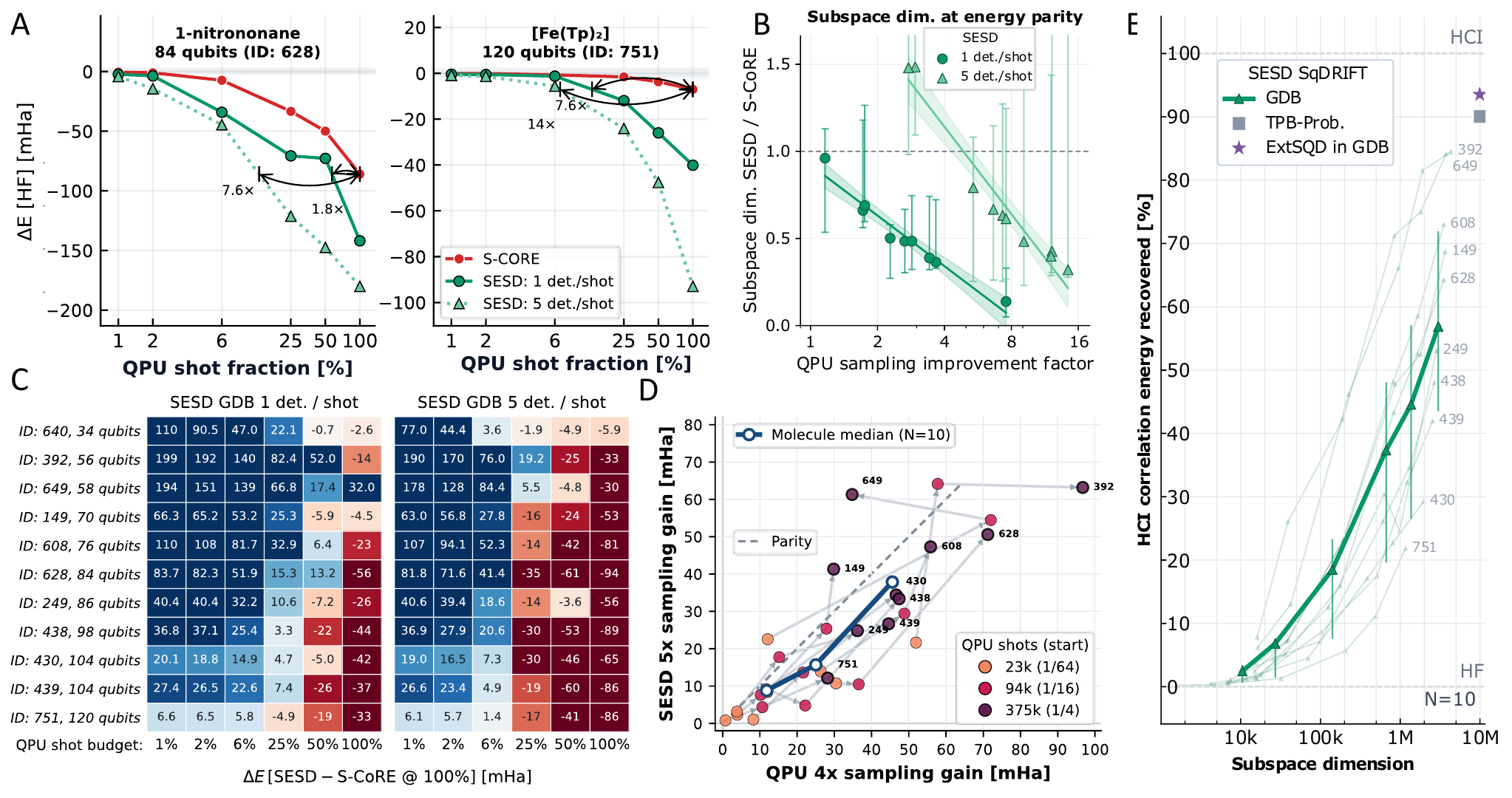}
    \caption{
    \textbf{QPU sampling and AI-assisted configuration generation in a representative SqDRIFT ablation.}
    Sampling subsets are nested fractions of the original 1.5 million measurements.
    \textbf{A}: Energy relative to Hartree--Fock versus QPU sampling fraction for two representative molecules, comparing S-CORE with SESD generating one or five configurations per measured sample in GDB.
    Arrows report the \textit{QPU sampling improvement factor}, i.e., the factor by which the QPU sampling budget can be reduced while reaching the same energy with SESD-recovered determinants,
    obtained by linear interpolation of the logarithmic sampling fractions.
    \textbf{B}: SESD recovers higher-quality determinants. As a function of the QPU sampling improvement factor, the ratio of the SESD subspace dimension to the S-CORE subspace dimension at equal energy. 
    Plot shows ten systems with more than 25 orbitals.
    Parity dimensions are log-interpolated between the two bracketing measurements, shown by whiskers.
    Lines and bands are linear fits in log sampling factor with $95\,\%$ confidence intervals.
    \textbf{C}: SESD-recovered energy relative to fully sampled S-CORE for one (left) or five (right) generated determinants per measured sample across the ten systems (plus ID 640) and six sampling fractions.
    Negative cells mean lower energy (better) than S-CORE at full sampling budget.
    \textbf{D}: QPU sampling outweighs AI sampling. Energy gain from fourfold QPU sampling against the gain from generating five SESD configurations from the same budget for ten systems with more than 25 orbitals.
    Thin paths connect budgets for each molecule, the thick path shows the median, and the diagonal denotes equal gain.
    The colors denote different fractions of QPU samples from which we either increase QPU sampling or SESD sampling.
    This forms a per-molecule trajectory whose molecule ID we denote in text near the largest fraction.
    \textbf{E}: Effect of ExtSQD.
    Fraction of the HCI correlation energy recovered as a function of the measured subspace dimension for SESD, together with fully sampled TPB and ExtSQD-GDB references.
    Thin lines show individual molecules and bold lines and markers the mean over the ten systems.
    }
    \label{fig:sampling_ablation}
\end{figure}

Since the physical determinant space grows combinatorially with active-space size, large-scale SQD is a sparse-sampling problem~\autocite{reinholdt_critical_2025}. 
To systematically investigate this regime, we reduce the QPU sampling budget for $14$ representative SqDRIFT systems (cf.~\hyperref[sec:ablation]{Methods}) and quantify how efficiently energetically useful determinants are extracted (\autoref{fig:sampling_ablation}).

Recovery efficiency can be quantified in two slightly different ways: the QPU sampling budget or the number of determinants (subspace dimension) required to reach a reference energy.
The former measures quantum sampling requirements while the latter measures the compactness of the recovered representation. 
For both comparisons, unlike the fixed-budget comparisons in \autoref{fig:maingrid}, the reference is the energy obtained from S-CORE recovery on all 1.5M samples, followed by direct GDB diagonalization (i.e., without ``inventive" steps like tensor-product closure or excitation expansion via ExtSQD).
\autoref{fig:sampling_ablation}\textbf{A} illustrates how the sampling improvement factor reported in~\autoref{fig:schema}\textbf{D} was derived:
Per molecule, we locate the two sampling fractions surrounding the reference energy crossing and then we interpolate the energy linearly against the logarithm of the sampling fraction~\autocite{reinholdt_critical_2025}. 
Among the ten selected systems with $>25$ orbitals, SESD reaches the reference in nine cases, with a median interpolated factor of \(2.7\times\), with increasing gains for more complex systems. 
Six of the ten systems improve on fully sampled S-CORE at half the samples (\autoref{fig:sampling_ablation}\textbf{C}).
When instead recovering five configurations per measured sample, we reach a median improvement of $7.4\times$, at the expense of incomparable subspace dimensions.
At only $25\,\%$ of the original QPU samples, this setting already surpasses fully sampled S-CORE in 9 of 11 systems (\autoref{fig:sampling_ablation}\textbf{C}). 

Since the QPU sampling improvement factor does not account for parity of subspace dimension, we additionally compare the number of determinants required to reach the same energy (\autoref{fig:sampling_ablation}\textbf{B}).
While SESD shows a median QPU sampling improvement of $2.7\times$, the median subspace dimension reduction is $2.06\times$, i.e., only $48.5\,\%$ of the determinants are necessary to match the S-CORE energy.
Note that this is an interpolation-based estimate, the whiskers in \autoref{fig:sampling_ablation}\textbf{B} span the range of the two measured subspace ratios.
However, six of the ten systems attain the reference energy or lower with at least \(25\%\) fewer determinants (cf.~\autoref{fig:sampling_ablation}\textbf{C}), suggesting a compactness advantage without interpolation.
Notably, this advantage increases with a higher QPU sampling improvement factor ($R^2=0.95$), which itself increases with the number of qubits (cf.~\autoref{fig:schema}\textbf{D}).
Overall this indicates that SESD discovers more informative configurations, rather than simply expanding the determinant pool.
Interestingly, when allowing SESD to generate five determinants per sample, the median QPU sampling improvement can be pushed from $2.7\times$ to $7.4\times$.
However, reaching energy parity then requires a higher relative budget of $62.3\,\%$ of the fully sampled S-CORE subspace dimension (\autoref{fig:sampling_ablation}\textbf{B}), indicating a trade-off between reduced sampling and subspace compactness.
This hints that we cannot simply replace quantum measurements with prolonged recovery sampling.

When directly comparing QPU and recovery sampling,~\autoref{fig:sampling_ablation}\textbf{D} shows that quadrupling the QPU sampling budget generally lowers the energy more than recovering five determinants per sample.
This trend is stable across absolute and relative energy gains (\autoref{fig:si_qpu_ai_sampling}\textbf{A,B}). 
In most systems, this advantage also exceeds the relative increase in subspace dimension (\autoref{fig:si_qpu_ai_sampling}\textbf{C}).
Thus, the quality of QPU determinants outweighs the quality of repeated classical recovery from the same noisy samples.
Since not all of these comparisons isolate determinant quality at fixed dimension, we assessed the SESD advantage at a constant subspace budget with TrimSQD diagonalized in TPB which revealed the same trend (\autoref{fig:si_sampling_trim}).
We further note that, at increasing scale, determinant discovery alone cannot recover the full correlation energy. 
With the full $1.5$\,M samples, unexpanded SESD subspaces recover only around $60\,\%$ of the HCI correlation energy on average. 
ExtSQD expansion raises this above $90\,\%$ through energy-informed subspace growth (\autoref{fig:sampling_ablation}\textbf{E}). 
Together, this shows that AI-assisted configuration recovery can partially compensate for reduced QPU sampling with gains arising from both more effective determinant discovery and increased subspace coverage. 

\begin{figure}[!ht]
    \centering
    \includegraphics[width=\linewidth]{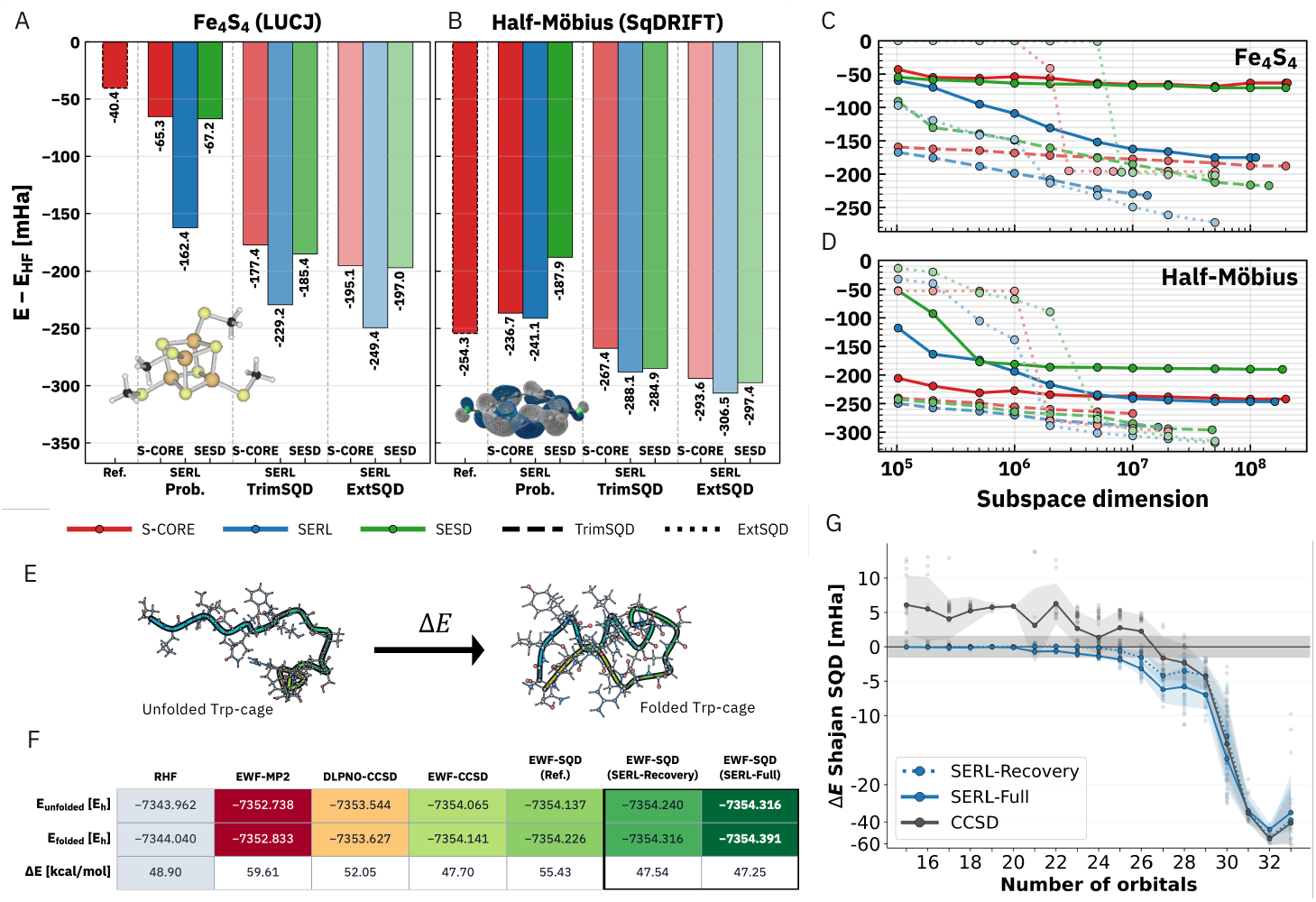}
    \caption{
    \textbf{Comparison of ground-state energies of Fe$_4$S$_4$, half-Möbius and Trp-cage protein with prior work.}
    \textbf{A}: Fe$_4$S$_4$, LUCJ ansatz: energy relative to Hartree--Fock, $E - E_\text{HF}$ [mHa], for each recovery and configuration selection method at a subspace dimension $d^2 = 3165^2$ (${\approx}10^7$).
    The reference value (\textit{Ref.}) is the lowest-energy SQD result of \citeauthor{robledo-moreno_chemistry_2025}~\autocite{robledo-moreno_chemistry_2025}, $-40.4$\,mHa at $d^2 {\approx} 9.8{\times}10^6$.
    The S-CORE/Probabilistic bar is self-consistent S-CORE after three iterations ($-65.3$\,mHa).
    \textbf{B}: Half-Möbius, SqDRIFT ansatz: as in \textbf{A}.
    The reference (\textit{Ref.}) is the 72-qubit, 15-excitation result of \citeauthor{piccinelli2026exploring}~\autocite{piccinelli2026exploring} ($-254.3$\,mHa at $d^2 = 3165^2$).
    The S-CORE/Probabilistic bar is self-consistent S-CORE after ten iterations ($-236.7$\,mHa).
    \textbf{C}: Fe$_4$S$_4$, LUCJ ansatz: $E - E_\text{HF}$ [mHa] against the actual subspace dimension obtained after configuration selection via subsampling (Probabilistic, TrimSQD) or expansion (ExtSQD).
    The S-CORE/Probabilistic data series uses three iterations per point as in \textbf{A}. S-CORE data with TrimSQD and ExtSQD are based on a single recovery iteration.
    \textbf{D}: Half-Möbius, SqDRIFT ansatz: as in \textbf{C}.
    The S-CORE/Probabilistic data series uses up to 15 iterations per point, most converging after 10--14 iterations.
    \textbf{E}: Folded and unfolded conformers of the 303-atom Trp-cage miniprotein. 
    Embedded Wave Function (EWF) calculations treat atomic fragments with $<15$ orbitals with FCI and remaining fragments ($15–33$ orbitals) with SQD.
    \textbf{F}: Conformer total energies (Ha) and their difference, \(\Delta E=E_{\mathrm{unfolded}}-E_{\mathrm{folded}}\) (kcal/mol), compared with classical calculations and the published EWF results~\autocite{shajan_molecular_2026}. 
    Both SERL protocols retain the original FCI contributions.
    Darker green means lower total energy of the conformer.
    Conformer energies are reconstructed using the partitioned-cumulant prescription.
    \textbf{G}: Fragment energy differences relative to the SQD-ExtSQD results of~\textcite{shajan_molecular_2026}, plotted against orbital count. 
    Dotted and solid blue curves show SERL-Recovery and SERL-Full, respectively; grey shows CCSD. 
    Negative values indicate lower fragment energies. 
    Lines connect the per-orbital mean and the shaded area indicates their standard deviation.
    Both SERL protocols use the original quantum measurements and fragment-specific subspace ceilings set by the published SQD dimensions before final ExtSQD.
    SERL-Full uses the ceilings also during the final ExtSQD.    
    }
    \label{fig:fe4s4_moebius}
\end{figure}

To contextualize the results of our large-scale benchmark, we revisit two challenging 72-qubit systems previously studied with SQD: the Fe$_4$S$_4$ cluster using LUCJ~\autocite{robledo-moreno_chemistry_2025} and the C$_{13}$Cl$_2$ molecule with half-Möbius topology using SqDRIFT~\autocite{roncevic_molecule_2026,piccinelli2026exploring} (\autoref{fig:fe4s4_moebius}\textbf{A},\textbf{B}; data collection described in~\hyperref[sec:si_casestudy_methodology]{Supplementary Material}). 
Both provide published reference energies against which we assess our recovery and subspace-identification strategies. 
For Fe$_4$S$_4$, the S-CORE-pipeline improvement over~\textcite{robledo-moreno_chemistry_2025} is likely due to their use of a Heron r1 processor whereas we used a Heron r3.
At comparable subspace dimension, SERL combined with ExtSQD-GDB achieves the lowest energies, improving on the published SQD results by $209$ mHa for Fe$_4$S$_4$ and $52$ mHa for half-Möbius.
Even conventional S-CORE benefits considerably from improved subspace identification: a single recovery iteration followed by ExtSQD yields $-195.1$ and $-293.6$ mHa relative to HF, outperforming probabilistic subsampling with three and ten self-consistent iterations, respectively.
While~\textcite{shirakawa2026closedloop} recently achieved a lower absolute energy on Fe$_4$S$_4$ with SQD, they used a $1000\times$ larger subspace (from $>15$M samples) rendering comparability to our work impossible.
The subspace-dimension scans (\autoref{fig:fe4s4_moebius}\textbf{C},\textbf{D}) reveal that TrimSQD improves gradually while ExtSQD exhibits percolation-like transitions where added configurations bridge previously disconnected regions of the Hilbert space.

To assess scalability of our method, we revisited the Embedded Wave Function (EWF) treatment of folded and unfolded conformers of the 303-atom Trp-cage miniprotein~\autocite{shajan_molecular_2026} (\autoref{fig:fe4s4_moebius}\textbf{E}), reusing the original LUCJ QPU measurements.
We compared \textit{SERL-Recovery} (i.e., substituting SERL for S-CORE in the published five-iteration TPB/probabilistic pipeline that uses final-ExtSQD) and \textit{SERL-full} (i.e., combining SERL with in-loop ExtSQD, GDB diagonalization and up to 15 iterations, see~\hyperref[sec:trp_cage]{Methods}).
Relative to the per-fragment SQD-reference~\autocite{shajan_molecular_2026}, both protocols lowered energies for most fragments ($73\%$ and $92\%$ respectively), with the largest gains at high orbital counts (\autoref{fig:fe4s4_moebius}\textbf{G}). 
SERL-full achieved lower energies and smaller subspaces than SERL-Recovery 
in $78\%$ (median subspace reduction: $49\%$), indicating more compact and energetically beneficial determinant selection.
Notably, both protocols also lowered the reconstructed energies of both conformers by around $100$\,mHa (SERL-Recovery) and $170$\,mHa (SERL-Full)~\autoref{fig:fe4s4_moebius}\textbf{F}).
The unfolded-folded conformer energy differences (47.54 and 47.25\,kcal/mol) was more consistent with the EWF-CCSD reference (47.70) than the SQD result leveraging S-CORE (55.43). 
The remaining gap to DLPNO-CCSD (52.05\,kcal/mol) thus stems from the embedding; tighter bath-orbital thresholds would narrow it at the cost of larger fragments, a regime SERL could make tractable.

\begin{figure}[!ht]
    \centering
    \includegraphics[width=\linewidth]{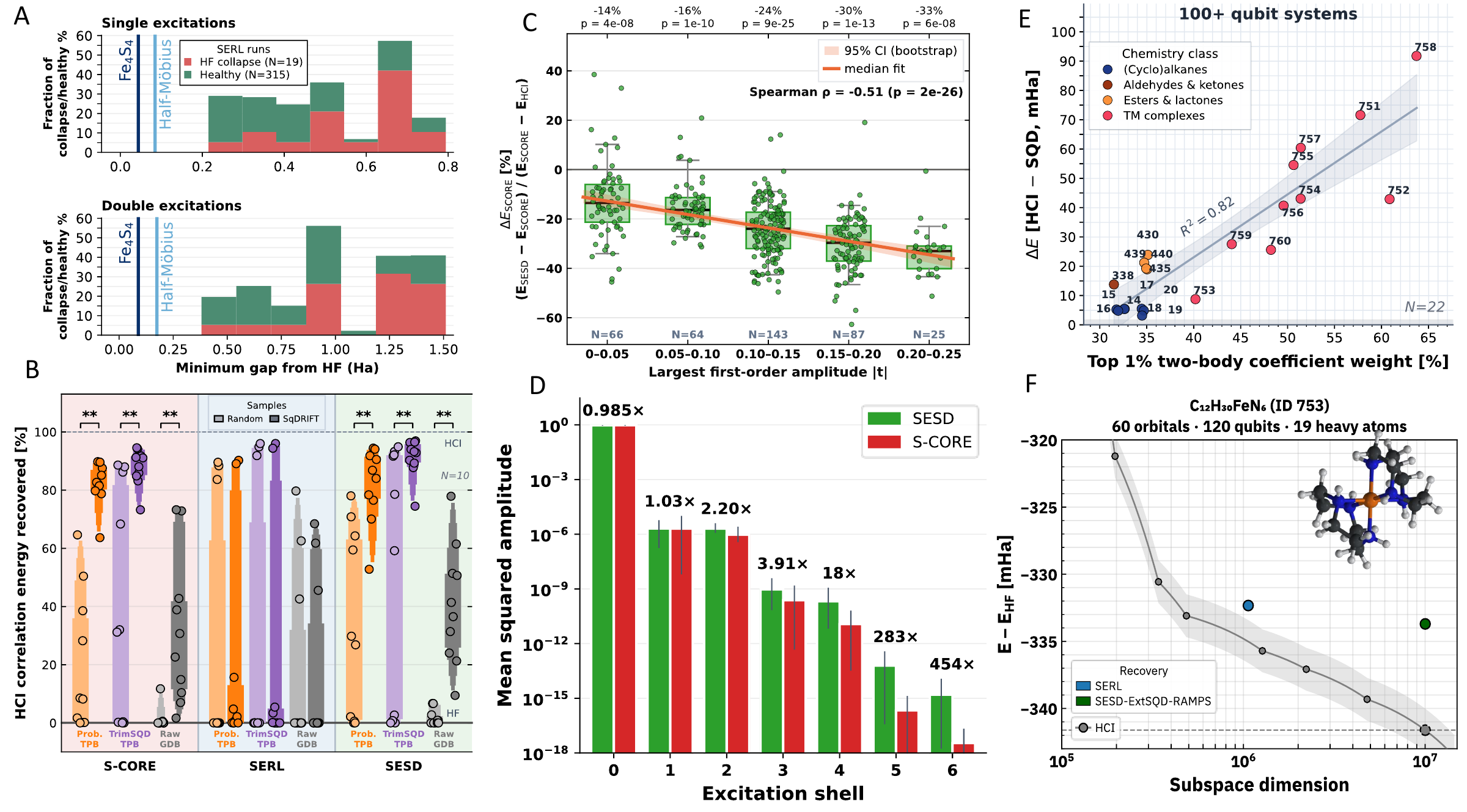}
    \caption{
    \textbf{Performance analysis and challenging molecular regimes.}
    \textbf{A}: Dissecting SERL failure modes. Distributions of the minimum single-determinant energy gap from Hartree--Fock among all single and double excitations against the success/failure of SqDRIFT SERL runs on systems with 26--40 orbitals.
    HF-collapse denotes recovery of $<1\,\%$ of the HCI correlation energy. 
    Each outcome group is normalized independently across the seven bins.
    Vertical lines locate Fe$_4$S$_4$ and half-Möbius.
    \textbf{B}: Random-sample control on 10 representative systems with more than $25$ orbitals, comparing uniformly random and SqDRIFT data across recovery and subspace-identification methods.
    Points are molecules and letter-value boxes summarize the fraction of HCI correlation energy recovered.
    Stars denote significance level from one-sided paired Wilcoxon signed-rank tests with Holm correction across the nine comparisons.
    \textbf{C}: When does SESD recovery help the most?
    Relative energy gain of SESD over S-CORE, for all systems with $>25$ orbitals and TrimSQD subsampling.
    Molecules are grouped by the largest first-order amplitude among all single and double excitations from Hartree--Fock (defined in~\hyperref[eq:first_order_amplitude]{Methods}).
    Spearman correlation is computed over all systems while the line is fitted to the box medians with an $R^2$ of 0.977. Confidence interval is computed via bootstrapping.
    \textbf{D}: Mean CI weight (defined in~\hyperref[eq:ci_weight]{Methods}; squared CI amplitudes) per excitation rank relative to HF, averaged across ten representative systems with $>25$ orbitals.
    Computed on recovered determinants without Cartesian-product closure or ExtSQD.
    The factors written above each shell's bars denote the increase in the mean CI weight of SESD's determinants relative to S-CORE's.
    \textbf{E}: Energy error of the best SQD result relative to HCI for the $N=22$ largest systems, against a measure of the imbalance of the terms in the two-body Hamiltonian (i.e., the fraction of the two-electron-integral $L_1$ weight carried by the $1\,\%$ largest coefficients).
    The best SQD result is selected over both ansätze and all recovery and subspace-identification methods. 
    The line is a linear fit and shading its $95\,\%$ confidence interval.
    \textbf{F}: Energy relative to HF versus subspace dimension for the 120-qubit transition-metal complex C$_{12}$H$_{30}$FeN$_6$ (ID 753), comparing SERL and SESD ExtSQD results for both ansätze with the HCI convergence curve.
    }
    \label{fig:perf_analysis}
\end{figure}

Interestingly, SERL outperformed SESD for both Fe$_4$S$_4$ and half-Möbius above, even though SESD was consistently superior in the large-scale benchmark.
We therefore analyzed features of the molecular Hamiltonian to identify failure modes and success regimes \textit{a priori}, i.e., to guide the choice of recovery strategy (\autoref{fig:perf_analysis}).
While SERL achieves the lowest energies for Fe$_4$S$_4$ and half-Möbius, it occasionally fails to recover useful support and thus collapses to the HF reference energy ($5.7\,\%$ of SqDRIFT runs with 26--40 orbitals were affected). 
Interestingly, these failures are associated with larger minimum diagonal-energy gaps between HF and its single and double excitations (\autoref{fig:perf_analysis}\textbf{A}). 
Notably, Fe$_4$S$_4$ and half-Möbius lie substantially below even the lowest gap found in the benchmark, suggesting that SERL's global exploration tends to be more challenging when energetically accessible excitations are scarce.

To further confirm the importance of physically informative quantum measurements, we replace SqDRIFT samples with uniformly random bitstrings (\autoref{fig:perf_analysis}\textbf{B}). 
Both S-CORE and SESD perform significantly better with QPU measurements across all three subspace-identification strategies (Holm-adjusted $p<0.009$).
In contrast, SERL shows no statistically significant deterioration with random samples,  which is consistent with its more global search and weaker inductive bias. 
However, when SERL was evaluated on random samples after conventional training, a strong deterioration was observed.
To identify molecular regimes where SESD is most effective, we examined its energy improvement over S-CORE in relation to the largest first-order amplitude (i.e., perturbative coefficient) among single and double excitations from HF (\autoref{fig:perf_analysis}\textbf{C}).
The median reduction in residual error relative to HCI increased from $13.5\,\%$ to $33.0\,\%$ with increasing amplitude magnitude (Spearman \(\rho=-0.51\)).
In other words, SESD is particularly beneficial when some excited determinants couple strongly to the HF reference.
This suggests that SESD is better at identifying beneficial corners in the Hilbert space.
To test this hypothesis, we analyzed the recovered CI wavefunctions and the CI weights (\autoref{fig:perf_analysis}\textbf{D}).
This revealed a slightly reduced Hartree--Fock weight ($0.985\times$) and substantially larger weights at higher excitation ranks, reaching $3.9\times$ for triples and $18\times$ for quadruples relative to S-CORE.
This suggests that SESD more effectively recovers contributions from higher excitations beyond the HF reference.
Furthermore, among the $22$ systems with $\geq100$ qubits (highest orbital and heavy-atom counts) the error of our SQD result relative to HCI correlates strongly with the concentration of two-electron integrals: the fraction of their total absolute weight carried by the largest $1\,\%$ explains $82\,\%$ of the variation in energy error ($p=7\cdot10^{-9}$; \autoref{fig:perf_analysis}\textbf{E}). 
The transition-metal complexes occupy much of this high-error regime, suggesting that strongly heterogeneous Hamiltonians pose a particular challenge for SQD.
As a representative challenging example, we examine the 120-qubit transition-metal complex C$_{12}$H$_{30}$FeN$_6$ (\autoref{fig:perf_analysis}\textbf{F}). LUCJ with SERL and SqDRIFT with SESD recover $97.4\,\%$ and $97.3\,\%$ of the HCI correlation energy, respectively, with approximately $10^{7}$ and $5.5\cdot 10^{6}$ determinants. 
Their energies remain only $8.8$ and $9.1$\,mHa above the HCI reference, respectively, although neither reaches chemical accuracy. 
This shows that AI-assisted SQD can recover most of the correlation energy even in large transition-metal active spaces. 

\section*{Discussion}

In this work we have presented the largest and most diverse SQD benchmark to date, spanning a wide range of systems, bonding patterns, and degrees of static correlation.
Across 760 molecules and 1,520 QPU experiments, we demonstrate that SQD performance for QSCI depends jointly on quantum sampling, configuration recovery, and subspace identification. 
SqDRIFT increasingly outperforms LUCJ with system size and shows that severe repeated determinant sampling is not a universal limitation of SQD.
Configuration recovery via our proposed SESD method improves or preserves ground-state energies in $93.4\,\%$ of QPU runs compared to the current state-of-the-art.
Moreover, SESD reaches S-CORE energies with approximately half as many determinants in a selected large-system ablation. 
This compactness advantage is supported directly by six of ten systems reaching the reference energy with at least \(25\%\) fewer determinants. 
It further translates to a roughly equivalent reduction in QPU-sampling requirements.
Interestingly, collecting more QPU samples remains energetically more effective than prolonged classical recovery.
Thus, while our results improve efficiency of recovery, the corresponding end-to-end computational savings remain to be quantified.
Combined with excitation-based expansion in the general determinant basis, our approaches outperform conventional pipelines and improve on previously published SQD energies for Fe$_4$S$_4$ and half-Möbius substantially at comparable classical budgets. 
The  Trp-cage results extend these benefits to embedded protein calculations and underline scalability.
Individual fragments, as well as the overall conformer energetics, consistently benefited from AI-driven recovery, yielding variational fragment-energy improvements of up to $\sim50$ mHa while reproducing EWF-CCSD conformer energy differences to within 1 kcal/mol.
Moreover, we identify Hamiltonian-derived features associated with success or failure of the proposed recovery methods, including a strong correlation between two-electron-integral concentration and residual energy error for the 22 most challenging systems. 
Together, these findings suggest that SqDRIFT with SESD and ExtSQD diagonalized in the GDB is a robust default for challenging molecular systems. 

A potential limitation of the quantum circuits used in our benchmark is their suboptimal fixed design and initialization with HF~\autocite{piccinelli_quantum_2025,drudis2026bowtie}.
The automatic MP2-based selection of the active-space may also be inadequate for strongly correlated transition-metal complexes. 
Furthermore, the theoretical sampling guarantees of SqDRIFT require sufficient initial-state overlap and a concentrated ground-state wavefunction~\autocite{piccinelli_quantum_2025}. 
Extending SQD workflows to solid state materials while benchmarking computational resources end-to-end against classical SCI will be essential to establish practical chemical utility and measure the benefits of sampling-based hybrid quantum-classical workflows for quantum chemistry.


\newpage
\section*{Methods}

\subsection*{Molecular Hamiltonians}

To systematically evaluate configuration recovery methods across diverse chemical environments, we constructed a reference dataset consisting of 760 molecular Hamiltonians spanning 16 chemical classes.
The dataset covers a wide spectrum of functional groups, bonding motifs, and electronic structures, including alkanes and cycloalkanes, alkenes and dienes, alkynes, arenes and heteroarenes, alcohols and phenols, ethers and acetals, aldehydes and ketones, carboxylic acids, esters and lactones, amides and lactams, amines, nitriles, nitro compounds and $N$-oxides, sulfur compounds, charged and zwitterionic molecules, as well as transition-metal (TM) complexes. 
The ten TM complexes with closed-shell singlet states were selected from the SSE17 transition-metal spin-state benchmark~\autocite{radon2024performance}.
Each of the other 15 classes is represented by 50 molecules.
All molecules in the set are closed-shell singlets with $N_\alpha = N_\beta$ spins, giving zero total spin $S = 0$ without unpaired electrons.
The molecular size ranges from 1--33 heavy atoms (mean 7.7), with active spaces comprising 10--60 spatial orbitals (mean 26.9), 10--92 active electrons (mean 36.9), and mapping to 20--120 qubits (mean 53.7).

Each molecular Hamiltonian was generated from three-dimensional molecular coordinates (\texttt{.xyz} files) using a four-stage automated electronic-structure pipeline implemented with the \texttt{PySCF} Python package:
\begin{enumerate}
    \item \textbf{Molecular setup.} Molecular geometries were obtained from XYZ files, optionally annotated with the net molecular charge (e.g., \texttt{charge -1}). This charge was used in the subsequent \texttt{PySCF} calculations; neutral charge ($0$) was assumed when no annotation was present. All calculations used the cc-pVDZ basis set.
    \item \textbf{Mean-field reference.} A restricted Hartree--Fock (RHF) calculation was converged to a self-consistent field energy tolerance of $10^{-10}$\,Hartree (maximum 300 cycles) to define the reference molecular orbital coefficients.
    \item \textbf{MP2 natural orbitals.} Second-order M{\o}ller--Plesset perturbation theory (MP2) was performed on the RHF reference. The resulting one-particle reduced density matrix (1-RDM) was transformed to the atomic orbital basis and diagonalized to obtain natural orbitals ordered by descending natural orbital occupation numbers (NOONs).
    \item \textbf{Active-space selection and integral generation.} 
    Active spaces were selected by retaining all natural orbitals whose NOON distance was greater than 0.02 from the fully occupied (2.00) or fully unoccupied (0.00) states, thereby capturing orbitals with fractional occupation indicative of strong correlation. 
    If more than 60 orbitals satisfied this criterion, those with the largest deviations were retained.
    In addition, the five highest occupied and five lowest virtual orbitals were always included to guarantee the presence of orbitals around the HOMO--LUMO gap. 
    The one- and two-electron integrals over the selected MP2 natural orbitals were transformed into the active-space basis and exported in the standard FCIDUMP format.
\end{enumerate}

The molecule dataset and its associated metadata, along with the corresponding FCIDUMP files and QPU samples, are available at \href{https://zenodo.org/records/23286514}{10.5281/zenodo.23286514}.

\subsection*{Qubit mapping and ansatz}

Second-quantized electronic Hamiltonians defined by the active-space integrals were mapped to qubit Hamiltonians via the Jordan--Wigner (JW) transformation~\autocite{jordan_uber_1928}, assigning one qubit per spin orbital and mapping the $N_{\mathrm{e}}$-electron Fock space to the computational basis of an $n$-qubit register ($n = 2 \times n_{\text{orb}}$), where $N_{\mathrm{e}}=N_\alpha+N_\beta$.
The Hartree--Fock (HF) reference determinant serves as the initial state for both considered circuit ans\"{a}tze.
Specifically, the $N_\alpha$ lowest-index $\alpha$-spin qubits and the $N_\beta$ lowest-index $\beta$-spin qubits are set to $|1\rangle$ by explicit $X$ gates on the corresponding Jordan--Wigner modes, while all remaining qubits are initialized to $|0\rangle$. Then, two different ans{\"a}tze were used to approximate the wavefunction of the molecular ground state.

We employed the local unitary cluster Jastrow (LUCJ) ansatz as described in prior work~\autocite{motta_bridging_2023, robledo-moreno_chemistry_2025}. For the closed-shell systems under study, we use the spin-balanced variant with shared orbital rotations between $\alpha$ and $\beta$ spin sectors. A single layer of orbital rotations and diagonal-Coulomb operators ($n_{\text{reps}}=1$) was used. 
Across the 760 molecules in this study, the two-qubit gate depths for LUCJ circuits range from 85 (methane, CH$_4$, ID 001) to 5007 (iron complex, ID 752) and total gate counts range from 2.8\,k to 167\,k.

Besides LUCJ, we also used the SqDRIFT ansatz~\autocite{piccinelli_quantum_2025}, which combines sample-based Krylov quantum diagonalization (SKQD) with qDRIFT randomized Trotterization to yield a set of randomized Hamiltonian-simulation circuits from which Krylov-subspace samples are collected.
Each SqDRIFT randomization $i$ applies a single first-order qDRIFT channel that approximates the real-time propagator $e^{-it H}$ by randomly drawing $N_{\text{groups}}$ unitary evolution gates, each sampled with probability proportional to its spectral weight, and applying them sequentially. Each randomization $i$ uses a distinct seed for the qDRIFT sampler.
The fermionic modes of each SqDRIFT circuit are reordered by an optimization that places strongly interacting orbitals next to each other. 
This shortens the Pauli strings that appear after mapping the modes to qubits via the JW transformation, thereby reducing the two-qubit gate depth~\autocite{piccinelli_quantum_2025}. 
We limited this optimization to $10$\,s per SqDRIFT circuit but note that allowing longer optimization times (e.g., $60$\,s) could further reduce two-qubit gate depths and improve ground-state energies, at the expense of additional classical preprocessing time.

The sweep parameters used to generate the SqDRIFT circuit family for a given molecule are the evolution time $t \in \{1.0,\,2.0,\,3.0\}$ in the propagator $e^{-itH}$, controlling how far the state evolves from the Hartree--Fock reference, and the number of qDRIFT groups per circuit $N_{\text{groups}} = 15$, corresponding to the excitation order explored. 
For each $(t, N_{\text{groups}})$ combination, $N_{\text{rand}} = 500$ independent randomizations are generated, resulting in a total of 1500 circuits per molecule.

Because each randomization is a distinct stochastic draw, the circuit depth and gate count vary across the ensemble for a given molecule. Across the 760-molecule set, the mean two-qubit gate depth per circuit ranges from 423 (acetonitrile, C$_2$H$_3$N, ID 551) to 3271 (iron complex, ID 755), with an average relative standard deviation of 47\,\% for each molecule. 
The mean total gate count varies from 2605 to 16178, with an average standard deviation of 35\,\%.

\subsection*{Quantum sampling experiments}

All quantum sampling experiments were executed on the \texttt{ibm\_aachen} superconducting processor (Heron r3).
The total number of samples per ansatz and molecule was $1.5\times10^6$, meaning that the LUCJ circuit for a molecule was sampled $1.5\times10^6$ times while each of the 1500 SqDRIFT circuits per molecule was sampled 1000 times. 
This resulted in a total of 2.3 billion samples and 224 QPU-hours across all experiments for the 760 molecules in the dataset.
Runtime was proportional to the transpiled two-qubit gate depth for both ansätze (\autoref{fig:si_depth}\textbf{C}) and corresponded to sampling rates of $\sim 1.6$--$3.8$\,kHz. 

For each experiment, we additionally collected the per-qubit readout errors and two-qubit gate errors either from the most recent device calibration data or from dedicated characterization experiments~\autocite{magesan2011scalable,bravyi2021mitigating}.
Based on these numbers, we then selected the qubit layout for the SqDRIFT runs.
Specifically, we excluded qubits with a readout error above $3\,\%$, and chose the chain maximizing the joint readout fidelity $\prod_i(1 - \varepsilon_i)$, where $\varepsilon_i$ is the readout error of qubit $i$.
The threshold was iteratively relaxed by a factor of 1.5 in case no valid chain of the required length was identified.
The readout and two-qubit gate errors were also used as input to some of the configuration recovery methods described below.
For LUCJ, the qubits are chosen to maximize the number of $\alpha$--$\beta$ interactions.

\subsection*{Configuration recovery}

\paragraph*{Self-consistent Configuration REcovery (S-CORE)}
Self-consistent configuration recovery~\autocite{robledo-moreno_chemistry_2025} is the de facto standard bitstring correction method and supported directly in Qiskit's SQD add-on~\autocite{qiskit-addon-sqd}.
The algorithm first filters the raw quantum samples to obtain an initial subset of valid bitstrings, from which it computes a baseline estimate of average orbital occupancies.
Once this information is available, S-CORE starts a series of self-consistent loops where (i) invalid input bitstrings are repaired and (ii) the average orbital occupancy estimates are updated. 
At each iteration, the algorithm scores candidate bit flips based on how well they restore expected physical symmetries such as particle number and spin, prioritizing changes that best match the observed occupancy profile. 
The updated occupancy estimates are applied to the invalid configurations in the original noisy sample set, while the valid and recovered configurations are combined to form the active subspace. The Hamiltonian is then projected and diagonalized over this enriched subspace to yield an updated ground-state approximation and a refined set of orbital occupancies. 
These self-improving loops continue for at most $15$ iterations or until the energy change drops below a convergence threshold of $10^{-3}$\,Hartree.
In this work, unless mentioned otherwise, we use S-CORE as a single-iteration recovery method.
S-CORE operates fundamentally as a \textit{heuristic} driven by energy minimization and symmetry restoration.
Our improvements in this work focus on inference approaches that treat the recovery problem as a probabilistic process. 

\paragraph*{Bayesian inference ensembles}
Bayesian inference ensembles select complementary recovery paradigms to combine the strengths of deterministic and probabilistic approaches. 
We propose to ensemble S-CORE together with two novel Bayesian approaches that infer the bitstring distribution based on the factorized posterior given the measurement likelihood, and priors on the physical constraints and hardware geometry. The three methods are combined by averaging the probabilities assigned to matching output bitstrings and renormalizing the union.

Before introducing the Bayesian approaches, we first describe the readout error model, occupancy prior and gate-risk prior that are used in the estimation of the posterior. 

{\textit{Readout Error Model}}.
Let $\mathbf{x} \in \{0,1\}^n$ denote the true quantum state bitstring and $\mathbf{y} \in \{0,1\}^n$ the measured outcome. 
We model readout errors via per-qubit confusion probabilities~\autocite{pokharel2024scalable}: $p_{01}^{(i)} = \mathbb{P}(y_i = 1 \mid x_i = 0)$ and $p_{10}^{(i)} = \mathbb{P}(y_i = 0 \mid x_i = 1)$.
Under a \emph{strong} assumption of independent qubit readout errors, the likelihood becomes tractable and factorizes:
$
\mathbb{P}(\mathbf{y} \mid \mathbf{x}) = \prod_{i=1}^n \mathbb{P}(y_i \mid x_i)
$

{\textit{Occupancy Prior}}.
The occupancy prior $\rho_i \in (0,1)$ represents the expected probability that qubit $i$ is occupied. We incorporate this via the logit transformation:
$
\text{logit}(\rho_i) = \log\left(\frac{\rho_i}{1-\rho_i}\right)
$
The occupancy prior is estimated from noisy measurements via marginal readout inversion and normalized to satisfy $\sum_i \rho_i = N_{\mathrm{e}}$.
Given noisy measurement counts $\{(y^{(k)}, m_k)\}$ where $m_k$ is the multiplicity of outcome $y^{(k)}$, we approximate the corrected distribution via:
$
\mathbb{E}[\text{counts}(\mathbf{x})] = \sum_k m_k \cdot p(\mathbf{x} \mid \mathbf{y}^{(k)})
\label{eq:count_correction}
$.
For each unique measurement $\mathbf{y}^{(k)}$, we
(i) sample $N_{\mathrm{corr}}=3$ corrected outcomes: $\mathbf{x}^{(k,\ell)} \sim p(\mathbf{x} \mid \mathbf{y}^{(k)})$ for $\ell=1,\ldots,N_{\mathrm{corr}}$;
(ii) weight each sample by $m_k / N_{\mathrm{corr}}$;
(iii) aggregate weighted samples across all measurements.

{\textit{Gate-Risk Prior}}.
The gate-risk prior $r_i$ encodes hardware topology information. Given a two-qubit gate error graph with edge weights $e_{ij} \in [0,1)$ representing gate infidelities, we:
(i) Convert to additive costs via 
$w_{ij} = -\log(1 - e_{ij})$; 
(ii) Compute all-pairs shortest paths on the weighted graph; and 
(iii) Define the gate-risk prior as:
$r_i = \min_{j \in \mathcal{O}_{\text{ref}}} d(j, i)$
where $\mathcal{O}_{\text{ref}}$ are occupied qubits in the reference state (e.g., Hartree--Fock) and $d(j,i)$ is the shortest path distance.
Disconnected qubits are assigned a cost of $10^3$.
This prior discourages occupying qubits that are topologically distant from the reference configuration through high-error gate connections.

{\textit{Posterior definition.}} In both Bayesian approaches, we seek to sample from the posterior distribution $p(\mathbf{x} \mid \mathbf{y})$ restricted to $\mathcal{X}_{N_{\mathrm{e}}}$.
This corresponds to sampling from the factorized model:
\begin{equation}
p(\mathbf{x} \mid \mathbf{y}) \propto \exp\left(\sum_{i=1}^n x_i \cdot w_i(\mathbf{y})\right), \quad \mathbf{x} \in \mathcal{X}_{N_{\mathrm{e}}}
\label{eq:posterior}
\end{equation}
where $\mathcal{X}_{N_{\mathrm{e}}} = \left\{\mathbf{x} \in \{0,1\}^n : \sum_{i=1}^n x_i = N_{\mathrm{e}}\right\}$
denotes the set of valid bitstrings satisfying the particle-number constraint.
The unary log-weight $w_i(\mathbf{y})$ combines three components as
\[
w_i(\mathbf{y}) =
\text{LLR}_i(\mathbf{y})
+ 0.7 \cdot \text{logit}(\rho_i)
- 2.0 \cdot r_i .
\]
The log-likelihood ratio quantifies measurement evidence for each qubit:
\begin{equation}
\text{LLR}_i(\mathbf{y}) = \log\frac{\mathbb{P}(y_i \mid x_i=1)}{\mathbb{P}(y_i \mid x_i=0)} = 
\begin{cases}
\log\frac{1-p_{10}^{(i)}}{p_{01}^{(i)}} & y_i = 1\\[0.3em]
\log\frac{p_{10}^{(i)}}{1-p_{01}^{(i)}} & y_i = 0
\end{cases}
\label{eq:llr}
\end{equation}
where $p_{01}^{(i)}$ and $p_{10}^{(i)}$ are per-qubit readout confusion probabilities.




{\textit{Particle-Constrained Bayesian Mitigation.}} The first Bayesian approach in the ensemble enforces the total particle-number constraint in~\autoref{eq:posterior}. Each noisy bitstring is corrected by enforcing the total electron count $N_{\mathrm{e}}$ to be fixed, while allowing arbitrary spin distributions.

{\textit{Spin-Constrained Bayesian Mitigation.}} The second approach further extends the particle constraint by enforcing separate conservation rules per spin sector.
Qubits are partitioned into $\alpha$-spin (qubits $1,\ldots,n/2$) and $\beta$-spin (qubits $n/2+1,\ldots,n$), and we enforce separate particle number constraints~\autocite{barkoutsos2022quantum}: $\sum_{i=1}^{n/2} x_i = N_\alpha$ and $\sum_{i=n/2+1}^{n} x_i = N_\beta$.

In both approaches, sampling employs the Gumbel-max trick with unit noise scale for efficient inference over the constrained state space~\autocite{maddison2017concrete}. 
The ensemble inherits complementary strengths: energy optimization and subspace discovery from S-CORE, hardware awareness and likelihood grounding from Bayesian inference, and physical fidelity from spin-aware constraints.

\subsubsection*{AI-assisted configuration recovery}
\paragraph*{Differentiable subset sampling.}
Both proposed learned configuration-recovery approaches (SERL and SESD, see below) formulate configuration recovery as a constrained top-$k$ subset-selection problem, building
on differentiable-subset-sampling methods
~\autocite{jang2017categorical,maddison2017concrete,xie2019reparameterizable,ahmed2023simple,wijk2025differentiable}, a generalization of the softmax to differentiably obtain $k$-hot samples.
The idea is to assign scores
to each orbital in each spin sector and select exactly
$N_\alpha$ and $N_\beta$ occupied orbitals.
Consequently, every generated configuration satisfies the required particle
numbers by construction and the search is restricted to the physical
configuration space
$\binom{n_{\mathrm{orb}}}{N_\alpha}
\binom{n_{\mathrm{orb}}}{N_\beta}$ rather than the exponential bitstring space $2^n$.

\paragraph*{Subspace Energy Reinforcement Learning (SERL).}
SERL leverages deep reinforcement learning~\autocite{shao2024deepseekmath}
to learn a stochastic mapping from noisy QPU measurements to spin-conserving electronic configurations.
For a circuit with $n$ qubits, each measured sample is represented by the bitstring
$\mathbf{y}=(y_1,\ldots,y_n)\in\{0,1\}^n$.
SERL also receives four circuit-level, per-qubit context vectors:
the empirical mean occupations
$\boldsymbol{\rho}=(\rho_1,\ldots,\rho_n)$,
the asymmetric readout-error probabilities
$\mathbf{p}_{01}$ with
$p_{01}^{(i)}=P\left( y_i=1 \middle| x_i=0 \right)$ and
$\mathbf{p}_{10}$ with
$p_{10}^{(i)}=P\left( y_i=0\middle| x_i=1 \right)$,
and hardware features
$\mathbf{g}=(g_1,\ldots,g_n)$ derived from the two-qubit gate-error graph.
The learned recovery policy is
\begin{equation}
    (\mathbf{s}^{\alpha},\mathbf{s}^{\beta})
    =
    f_{\theta}
    \!\left(
        \mathbf{y},
        \boldsymbol{\rho},
        \mathbf{p}_{01},
        \mathbf{p}_{10},
        \mathbf{g}
    \right),
\end{equation}
where $\mathbf{s}^{\alpha}$ and $\mathbf{s}^{\beta}$ are orbital-selection scores for the two spin sectors.
The measured bitstring $\mathbf{y}$ and the per-qubit context
$\mathbf{h}_i=
(\rho_i,p_{01}^{(i)},p_{10}^{(i)},g_i)$
are embedded separately into fixed-dimensional latent representations, which are concatenated and processed by a multi-layer perceptron (MLP) with three hidden layers of width 256.
The electron number is supplied separately as a hard decoding constraint rather than as an input feature to the MLP.
We then employ the sigmoid top-$k$ relaxation of
\textcite{wijk2025differentiable} in which
$
    \tilde z_i =
    \sigma\!\left(\frac{s_i}{\tau}+a\right)
$ and $
    \sum_i \tilde z_i = k ,
$
where $\tilde{\mathbf z}\in[0,1]^n$ and the scalar shift $a$ is determined
independently for each sample such that the relaxed selection has total mass
$k$.
Discrete $k$-hot subsets are subsequently drawn using Pareto subset
sampling~\autocite{wijk2025differentiable}.
The top-$k$ selector provides both the continuous relaxation and the
corresponding discrete subset whose subset log-probabilities enter the policy-gradient objective below.
Thus, this is a joint prediction where multiple orbital occupations may change simultaneously.

We train SERL directly against the quality of the recovered configuration subspace using Group Relative Policy Optimization (GRPO)~\autocite{shao2024deepseekmath}.
For each noisy input $\mathbf{y}_b$, the policy generates $G=16$ candidate
subspaces $\{\mathcal{S}_{b,g}\}_{g=1}^{G}$, each comprising $K_{\mathrm{SERL}}=64$ sampled
configurations. 
Each group receives an energy-based reward $R_{b,g}=-E_0(\mathcal{S}_{b,g})$ determined from the Hamiltonian projected into the recovered subspace.
Because the Hartree--Fock determinant is retained independently during
configuration recovery, candidate groups containing the HF
configuration are penalized.
Moreover, to discourage collapse onto repeatedly generated configurations, we further
augment the reward by a diversity term $d=0.25
    \frac{|\mathrm{unique}(\mathcal{S}_{b,g})|}{K_{\mathrm{SERL}}}
$.
GRPO advantages are computed independently across the $G$ candidate subspaces
generated from the same noisy input:
$
    A_{b,g}
    =
    \frac{R_{b,g}-\mu_b}{\sigma_b+\epsilon},
$
where $\mu_b$ and $\sigma_b$ denote the mean and standard deviation of the
$G$ rewards and $\epsilon=10^{-8}$. Inputs for which
$\sigma_b\leq10^{-4}$ are assigned zero advantage.
Finally, we use one on-policy optimization update per rollout batch,
\begin{equation}
    \mathcal{L}_{\mathrm{GRPO}}
    =
    -\frac{1}{BG}
    \sum_{b=1}^{B}\sum_{g=1}^{G}
    A_{b,g}
    \sum_{k=1}^{K_{\mathrm{SERL}}}
    \log \pi_\theta
    \left(
        \hat{\mathbf{x}}_{b,g,k}\mid\mathbf{y}_b
    \right).
\end{equation}
We omit the reference-policy KL regularization
of the original GRPO formulation.
Models were optimized with Adam using a learning rate of $10^{-4}$, a batch size of 16 noisy configurations, and at most 1,000 optimization steps, with early stopping after 50 evaluations without improvement.
The MLP contained three hidden layers of width 256 and a total of $\sim2$\,M parameters.
At recovery time, three configurations were sampled per invalid measured bitstring at temperature $\tau=1$; spin-valid measured configurations and the Hartree--Fock configuration were retained and the resulting configuration pool was deduplicated before subspace identification.

\paragraph*{Subspace energy self-distillation (SESD).}
Whereas SERL leverages subspace energies as reinforcement-learning rewards, SESD uses them to construct energy-informed pseudo-labels that are iteratively distilled into a supervised recovery signal, first from S-CORE and later from the model itself.

Architecturally, SESD maps individual noisy QPU measurements to spin-conserving electronic configurations using an encoder-only transformer~\autocite{vaswani2017attention}.
Given a noisy bitstring $\mathbf{y}$, each qubit value is combined with a learned positional embedding and processed by a six-layer transformer with embedding dimension 256 and eight attention heads.
A linear output layer produces one score per orbital, and subsequent differentiable top-$k$-subset selection~\autocite{maddison2014sampling} converts these scores into a valid configuration by construction.

Training proceeds by generating $K_{\mathrm{SESD}}$ candidate corrections
$
    \mathcal{C}_b
    =
    \left\{
        \hat{\mathbf{x}}_{b,1},\ldots,\hat{\mathbf{x}}_{b,K_{\mathrm{SESD}}}
    \right\}
$
for each noisy input $\mathbf{y}_b$, where $K_{\mathrm{SESD}}$ is set by the curriculum below.
Candidates from $B=128$ inputs are pooled into a common subspace
$\mathcal{S}=\bigcup_{b=1}^{B}\mathcal{C}_b$, and the Hamiltonian projected
into this subspace is diagonalized: $
    \mathbf{H}_{\mathcal{S}}\mathbf{c}
    =
    E_0\,\mathbf{c}
$, where $E_0$ is the lowest eigenvalue (the subspace ground-state energy) and
$\mathbf{c}$ the corresponding eigenvector of CI coefficients over the
configurations in $\mathcal{S}$.
The resulting ground-state CI coefficients are used to assign an importance
score $w_{b,k}$ to each candidate, based on the marginal squared CI amplitudes
of its $\alpha$- and $\beta$-spin strings.
For each input, these scores define a normalized distribution
$\mathbf{x}^{*}_b
    \sim
    \operatorname{Categorical}\!\left(\mathbf{w}_b\right)$
from which one candidate $\mathbf{x}^{*}_b$ is sampled as the pseudo-label.
The model is then trained to reproduce these energy-informed pseudo-labels
using binary cross-entropy on its per-orbital logits $\mathbf{s}_b$,
\begin{equation}
    \mathcal{L}_{\mathrm{SESD}}
    =
    -\frac{1}{B}
    \sum_{b=1}^{B}
    \sum_{i=1}^{n}
    \left[
        x^{*}_{b,i}\log\sigma(s_{b,i})
        +
        (1-x^{*}_{b,i})\log\!\left(1-\sigma(s_{b,i})\right)
    \right].
\end{equation}
Inputs whose candidate configurations receive indistinguishable importance
scores are excluded from the loss.
We then employ a three-stage curriculum:
\begin{enumerate}[leftmargin=1.2em, labelsep=0.3em, label=\arabic*., nosep, before=\vspace{-\parskip}, after=\vspace{-\parskip}]
\item $K_{\mathrm{SESD}}=1$ S-CORE candidate per input (until step $4{,}000$).
\item $K_{\mathrm{SESD}}=5$ S-CORE candidates per input (until step $6{,}000$).
\item $K_{\mathrm{SESD}}=5$ candidates generated by the current SESD model.
\end{enumerate}\vspace{-\baselineskip}
After step $6{,}000$, the SESD model thus closes the self-distillation loop.
To guarantee configuration diversity while remaining in proximity to the noisy measurements, SESD restricts recovery to valid configurations within Hamming distance
$d_{\min}(\mathbf{y})+2$ of $\mathbf{y}$, where $d_{\min}(\mathbf{y})$ is the minimum number of bit flips to correct
$(N_\alpha,N_\beta)$ occupations.
The additional two flips correspond to a single excitation.
Thus, instead of searching the full
$\binom{n_{\mathrm{orb}}}{N_\alpha}\binom{n_{\mathrm{orb}}}{N_\beta}$ configuration space, SESD explores only a local neighborhood around each noisy measurement.
SESD was trained for at most 8,000 steps with AdamW using a learning rate of
$10^{-4}$, batch size 128, zero weight decay, and gradient clipping at 10.
SESD and SERL models are trained per (molecule, ansatz) pair.

\subsection*{Subspace identification}
Subspace identification maps the recovered configuration pool to the determinant space in which the Hamiltonian is diagonalized. 
We consider two coupled design choices: how this space is represented and how configurations are selected to satisfy a fixed classical diagonalization budget.
Unless stated otherwise, our budget is $D_{\max}=3165^2=10{,}017{,}225$ determinants following~\textcite{piccinelli2026exploring}.

\textbf{Diagonalization basis.} Most chemistry applications of SQD use a spin-factorized \textbf{tensor-product basis} (TPB)~\autocite{robledo-moreno_chemistry_2025,barison_quantum-centric_2025,liepuoniute2025quantum,piccinelli2026exploring,shirakawa2026closedloop}:
Each recovered determinant is split into its $\alpha$- and $\beta$-spin strings, which are deduplicated separately and combined by Cartesian product.
These closed-shell calculations symmetrize the spin sectors such that $m$ retained bitstrings span up to $m^2$ determinants. 
This product closure enlarges the variational space by introducing $(\alpha,\beta)$ pairings that were not directly sampled, thereby trading fidelity to the sampled determinant set for a more densely connected Hamiltonian~\autocite{robledo-moreno_chemistry_2025}.
This is the only currently supported behavior in Qiskit's SQD add-on~\autocite{qiskit-addon-sqd}. 
A different convention is common in quantum-selected configuration interaction (QSCI), where the Hamiltonian is diagonalized directly in the span of selected full Slater determinants~\autocite{kanno_quantum-selected_2026,sugisaki2025hamiltonian}.
When operating in the \textbf{general determinant basis} (GDB), each recovered bitstring contributes exactly one determinant, and its measured $(\alpha,\beta)$ pairing is preserved: no additional configurations arise from Cartesian closure, and the entire budget is spent on measured or recovered determinants. 
The resulting space is therefore more compact and faithful to the sampled configurations, but can be substantially sparser and may contain disconnected components. In the present work, we compare both TPB and GDB approaches as detailed below.

\textbf{Configuration selection.} With $1.5$\,M QPU samples and $D_\textrm{max}>10$\,M, the second design choice follows from the first: whether the pool must be \emph{reduced} or can be \emph{grown}. 
Under the TPB the quadratic scaling bottlenecks our budget to admit only $\sqrt{D_\textrm{max}}=3165$ half-strings per sector (three orders of magnitude below the pool).
In GDB, by contrast, all recovered determinants can proceed to diagonalization and the pool can even be expanded with unmeasured but energetically plausible determinants to reach $D_\textrm{max}$.
We accordingly compare three regimes at a fixed subspace dimension, isolating the identification strategy from the amount of classical work: two reduction schemes feeding into a TPB solver, \emph{probabilistic subsampling} and \emph{TrimSQD}~\autocite{merz_crossing_2026}, and one expansion scheme feeding to a GDB solver, \emph{ExtSQD}~\autocite{barison_quantum-centric_2025}.
In all cases, we enforce inclusion of the Hartree--Fock determinant as well as all measured valid QPU samples.
Throughout, the projected Hamiltonian is diagonalized with the Davidson algorithm~\autocite{davidson} (as in PySCF~\autocite{sun2018pyscf} or SBD~\autocite{shirakawa2026closedloop}). 
We used the \texttt{TorchSCISolver}, a pure-PyTorch implementation as described in~\autocite{golts2026eigensolvers} and always diagonalize on a single-GPU (NVIDIA A100 $80$\,GB).
For the single- and double-excitation analysis, we define the first-order amplitude of a determinant $D$ relative to the Hartree--Fock reference as
\phantomsection\label{eq:first_order_amplitude}
$
t_D = \frac{\langle D|\hat{H}|\mathrm{HF}\rangle}{E_{\mathrm{HF}} - E_D}
$ where $E_D = \langle D|\hat{H}|D\rangle,$
and $E_{\mathrm{HF}} = \langle\mathrm{HF}|\hat{H}|\mathrm{HF}\rangle$.
\phantomsection\label{eq:ci_weight}
For a CI expansion, $c_D$ denotes the coefficient of determinant $D$, and its CI weight is defined as $w_D = |c_D|^2$.

\subsubsection*{Probabilistic subsampling}
Probabilistic subsampling is the conventional scheme supported by Qiskit's SQD add-on~\autocite{qiskit-addon-sqd}. 
We refer to S-CORE recovery coupled with this probabilistic sampling as the \textit{S-CORE pipeline} which constitutes our default.
Given the recovered configurations and the empirical frequencies of each sampled bitstring, it draws $B_{\mathrm{sub}}=3$ batches of $D_{\mathrm{sub}}=7{,}000$ determinants each, sampling without replacement within a batch and with replacement across batches.
Each batch is split into its single-spin halves, which are ranked by frequency (merged across spin sectors due to spin symmetrization). 
The resulting half-strings are truncated to $\sqrt{D_{\max}}$ half-strings, with the Hartree--Fock reference and any carryover strings from the previous SQD iteration always placed ahead of the sampled ones. We carried out a maximum of 15 iterations or until the convergence criterion of $\delta{E}=10^{-3}$\,Ha was reached for the ground-state energy.
Every batch is diagonalized independently and the lowest resulting energy is retained, so the $B_{\mathrm{sub}}$ batches act as independent stochastic probes of the recovered pool rather than a single consensus selection.
\subsubsection*{Trimmed subspace quantum diagonalization (TrimSQD)}
TrimSQD introduces a two-level configuration-selection procedure in which determinants are first evaluated within local subspaces and the locally important configurations are subsequently pooled and re-diagonalized in a common global subspace~\autocite{merz_crossing_2026}. 
\textcite{merz_crossing_2026} embed this trimming in the iterative configuration-recovery and carryover loop followed by an ExtSQD-style expansion of the retained configurations.
To isolate subspace identification from configuration recovery, we adapt the two-level trimming procedure as a pure reduction scheme on the already recovered configuration pool. 
Recovered determinants are first ordered according to their diagonal energy \(E_D=\langle D|\hat H|D\rangle\) and partitioned into connectivity-aware local groups of up to $400$ configurations. 
Each group is diagonalized and every observed determinant \(D\) is scored by its CI weight $w_D$; the highest-scoring $25\,\%$ of each group are retained.
The local survivors are then combined into a global candidate pool of at most $3{,}500$ determinants and diagonalized jointly. 
Determinants are again ranked by $w_D$, and the highest-scoring $75\,\%$ are retained subject to the requested output budget $D_{\mathrm{sub}}B_{\mathrm{sub}}$.
The formation of $B_{\mathrm{sub}}$ batches with $D_{\mathrm{sub}}$ determinants each as well as the subsequent count-based half-string ranking and carryover logic follows the probabilistic subsampling above.
Note that TrimSQD was selected after a thorough preliminary exploration of further subsampling techniques based on single-determinant energies (probabilistic or greedy), an occupancy prior from the noisy samples and others (cf.~\autoref{fig:si_subsampling_ablation}).

\subsubsection*{Extended sample-based quantum diagonalization (ExtSQD).}
ExtSQD expands the recovered determinant space by applying fermionic excitations to configurations with high CI amplitudes~\autocite{barison_quantum-centric_2025}. 
We adapt ExtSQD as an expansion strategy for the general determinant basis (GDB). 
Because expansion precedes the final diagonalization in our pipeline, we first perform an auxiliary diagonalization of the recovered configurations in GDB to estimate their CI amplitudes. 
The remaining procedure follows~\textcite{barison_quantum-centric_2025}: configurations with coefficient magnitude $|c_D| \geq 10^{-3}$ are selected as expansion seeds.
Then, spin-preserving single and double excitations are generated, while restricting electron deletions to Hartree--Fock occupied orbitals and electron creations to Hartree--Fock virtual orbitals, thus ensuring that the expansion moves further away from HF.
All recovered configurations are retained, while newly generated determinants are deduplicated against both the recovered pool and previously generated configurations.
Expansion proceeds until $D_{\max}$ is reached or no further eligible configurations can be generated.
The resulting full $(\alpha,\beta)$ determinants are then diagonalized directly in a single GDB, without the Cartesian-product closure.
Thus, whereas probabilistic subsampling and TrimSQD reduce the recovered pool before constructing a TPB, ExtSQD uses the available classical budget to enlarge the explicitly represented determinant space.

\subsection*{Classical references}
We compare against three classical configuration-interaction references. 
\paragraph{CISDTQ.} Following the standard excitation-truncated CI hierarchy~\autocite{shavitt1998history}, this baseline constructs the determinant space directly from the HF reference by generating spin-preserving single, double, triple, and quadruple excitations. 
The expansion is capped at our $D_{\max}$ budget and evaluated in the GDB, ensuring that no excitations beyond quadruples are retained. 
If the CISDTQ space exceeds $D_{\max}$, a randomly selected set of determinants from the last included shell is kept.
\\

\textbf{Full CI.} 
Where computationally tractable we compute the full configuration-interaction (FCI) ground-state energy within the chosen active space~\autocite{knowles1984new} with the Davidson eigensolver~\autocite{davidson}. 
This was performed for $N_{\mathrm{mol}}=129$ molecules where the active space contained no more than $2.4\cdot10^{8}$ determinants (all molecules with $\leq 16$ orbitals and no molecule with $\geq 21$ orbitals).
We further used the truncated Davidson method~\autocite{cotton_truncated_2022,van_elst_truncated_2026} to calculate an upper-bound ground-state energy for $N_{\mathrm{mol}}=340$ molecules with 10--25 orbitals.
For the $N_{\mathrm{mol}}=129$ molecules, the bound was tight, never exceeding $0.11$\,mHa.
Both methods used up to $64$ cores and $2$\,TB of RAM.

\paragraph{Heat-bath CI.}
As a scalable selected-CI reference, we use variational heat-bath configuration interaction (HCI)~\autocite{holmes2016heatbath} as implemented in DICE~\autocite{sharma2017semistochastic}.
The HCI determinant space is grown iteratively using the heat-bath selection criterion, with a progressive tightening of its threshold from $\epsilon_1=10^{-3}$ to $10^{-5}$.
No second-order perturbative correction is included.
To compare HCI at the same classical subspace budget used for SQD, we evaluate its variational energy at $D_{\max}=3165^2$ determinants.
If the HCI calculation converges before reaching this size, we use its final variational energy directly.
If the iterative HCI calculation grows beyond $D_{\max}$, we linearly interpolate the energy between the two consecutive HCI iterations around $D_{\max}$.

\subsection*{Determinant enrichment factor}
\label{sec:enrichment}
Prior SQD studies have assessed the quality of the QPU measurement distribution through the fraction of valid measurements~\autocite{robledo-moreno_chemistry_2025} and compared that to random sampling~\autocite{barroca2026scaling}. 
Sampling efficiency has also been quantified through the number of unique determinants discovered per sample~\autocite{reinholdt_critical_2025}. 
We combine these perspectives and introduce the
\emph{determinant enrichment factor} (DEF), which measures the number of \emph{distinct} valid determinants observed relative to its finite-sampling expectation under uniform sampling.
For an active space of $n_{\mathrm{orb}}$ spatial orbitals with
$(N_\alpha,N_\beta)$ electrons, the dimension of the corresponding determinant
space is
$
V=
\binom{n_{\mathrm{orb}}}{N_\alpha}
\binom{n_{\mathrm{orb}}}{N_\beta},
$
whereas the full bitstring space has dimension
$M=2^{2n_{\mathrm{orb}}}$.
Taking uniform sampling over the full bitstring space as reference, after $N_{\mathrm{samples}}$
independent samples, any given determinant is observed at least once with
probability $1-(1-1/M)^{N_{\mathrm{samples}}}$.
Accordingly, we define
\begin{equation}
    \eta_{\mathrm{DEF}}
    =
    \frac{U_{\mathrm{valid}}}
    {\mathbb{E}_{\mathrm{unif}}\!\left[U_{\mathrm{valid}}\right]}
    =
    \frac{U_{\mathrm{valid}}}
    {
    \binom{n_{\mathrm{orb}}}{N_\alpha}
    \binom{n_{\mathrm{orb}}}{N_\beta}
    \left(
        1-
        \left(
            1-2^{-2n_{\mathrm{orb}}}
        \right)^{N_{\mathrm{samples}}}
    \right)
    },
\end{equation}
where $U_{\mathrm{valid}}$ is the number of distinct determinants in the target
$(N_\alpha,N_\beta)$ sector observed in the QPU samples.
Thus, $\eta_{\mathrm{DEF}}>1$ indicates that the QPU discovers distinct
determinants from the target sector more efficiently than uniform sampling.
For $N_{\mathrm{samples}}\ll M$, repeated draws from the uniform reference are negligible and
$
1-(1-1/M)^{N_{\mathrm{samples}}}\simeq N_{\mathrm{samples}}/M
$.
Consequently,
$
\mathbb{E}_{\mathrm{unif}}[U_{\mathrm{valid}}]
\simeq N_{\mathrm{samples}}V/M=N_{\mathrm{samples}}p_{\mathrm{valid}},
$
where $p_{\mathrm{valid}}=V/M$ is the probability of drawing a valid determinant
under uniform sampling.
This yields
$
\eta_{\mathrm{DEF}}
\simeq
(U_{\mathrm{valid}}/N_{\mathrm{samples}})/p_{\mathrm{valid}}.
$
If repetitions among the QPU-sampled valid determinants are likewise rare,
$U_{\mathrm{valid}}\simeq N_{\mathrm{valid}}$.
Then our determinant enrichment
factor $\eta_{\mathrm{DEF}}$ approaches the naive validity-mass enrichment
$
\eta_{\mathrm{mass}}
=
(N_{\mathrm{valid}}/N_{\mathrm{samples}})/p_{\mathrm{valid}}
$ (cf.~\autoref{fig:si_depth}\textbf{A}).

\subsection*{Representative ablation studies}
\label{sec:ablation}

For the QPU subsampling and randomized-sampling ablations, we selected $14$ representative molecules from the full benchmark.
The semi-automated selection aimed to cover diverse, high-quality runs with large margin for improvement by configuration recovery.
Molecules were selected based on the QPU determinant enrichment factor, the energy improvement relative to S-CORE, the distance to the HCI reference as well as the coverage across orbital-count ranges and chemical classes.
The final set spanned four systems with FCI results available:
ID $001$ (methane, alkanes and cycloalkanes, $10$ orbitals), ID $140$ (prop-2-ynenitrile, alkynes, $13$), ID $379$ (2-hydroxyacetic acid, carboxylic acids, $19$) and ID $640$ (bromo(nitro)methane, nitro compounds and $N$-oxides, $17$).
The remaining set of ten systems goes up to $60$ orbitals: 
ID $149$ (dec-1-yne, alkynes, $35$ orbitals), ID $249$ (undecan-3-ol, alcohols and phenols, $43$),   ID $392$ (4-cyanobutanoic acid, carboxylic acids, $28$), ID $430$ (cyclohexyl heptanoate, esters and lactones, $52$), ID $438$ (propyl nonanoate, esters and lactones, $49$), ID $439$ (butyl nonanoate, esters and lactones, $52$), ID $608$ (1-nitrooctane, nitro compounds and $N$-oxides, $38$), ID $628$ (1-nitrononane, nitro compounds and $N$-oxides, $42$), ID $649$ (4-nitrobutan-1-amine, nitro compounds and $N$-oxides, $29$), and ID $751$ ([Fe(Tp)$_2$], transition metal complexes, $60$).
For each molecule and ansatz, recovery was evaluated using QPU fractions of $1/128$, $1/64$, $1/16$, $1/4$, $1/2$, and $1$ of the original $1.5$\,M samples. 
The samples were drawn randomly but subsets were nested, so each larger fraction contains the samples in every smaller fraction. 
Importantly, recovery model trainings (SESD and SERL) were repeated independently for every sampling fraction.
In the randomized-sampling control, the measured QPU samples were replaced with uniformly random bitstring draws from the full computational basis.
For the subsampling calculations in the general determinant basis (GDB), the reported subspace dimension is the number of distinct full determinants retained in the Hartree--Fock-connected component (a direct Hamiltonian coupling joins determinants differing by at most two electron excitations). 
Note that additional samples can bridge previously disconnected candidates to the Hartree--Fock component.

\subsection*{Trp-cage comparison}
\label{sec:trp_cage}
We used the Embedded Wave Function (EWF) partition and STO-3G fragment Hamiltonians for the folded and unfolded conformers of the 303-atom Trp-cage miniprotein from~\textcite{shajan_molecular_2026}.
We obtained data from:~\url{https://github.com/MIQuLab/ewf-geom-opt}.
The resulting SQD fragments contain 15--33 orbitals (Figure~7 in~\textcite{shajan_molecular_2026}).
Atomic fragments with $n_{\mathrm{orb}}<15$ were treated with FCI.
Each conformer has 303 atomic fragments: 152 FCI and 151 SQD fragments for folded, and 150 FCI and 153 SQD fragments for unfolded.
We retained the original FCI contributions and recomputed the SQD contributions from the released LUCJ counts ($10^6$ samples per fragment).
We tested two protocols.

The \emph{recovery-substitution} protocol reproduced Shajan et al.'s released batching, spin symmetrization, iteration limits, and convergence thresholds exactly, with SERL replacing S-CORE.
It used probabilistic subsampling ($B_{\mathrm{sub}}=10$, $D_{\mathrm{sub}}=3{,}000$), spin-symmetrized TPB, and at most five recovery iterations, with energy and occupancy tolerances of $10^{-8}$\,Ha and $10^{-5}$.
Following the released implementation, occupancies came from the lowest-energy batch and the lowest-energy iteration was retained.
Expansion was applied only in the final ExtSQD step: spin-preserving singles from seeds with $w_D\geq10^{-5}$, allowing all occupied-to-empty orbital moves within each determinant.

The \emph{full-pipeline} protocol combined SERL, GDB diagonalization, and in-loop ExtSQD, retaining HF and spin-valid measurements without probabilistic subsampling.
Before amplitude screening, RAMPS~\autocite{nation_generalized_2026} expanded from HF to at most $50{,}000$ determinants, with recursion depth four and perturbative selection tolerance $10^{-8}$\,Ha.
In-loop and final ExtSQD generated HF occupied-to-virtual singles and doubles from seeds with $|c_D|\geq10^{-3}$.
We forced the final ExtSQD expansion to not exceed the subspace dimension of the original run~\autocite{shajan_molecular_2026}.
We allowed 15 recovery iterations, with energy and occupancy tolerances of $10^{-3}$\,Ha and $10^{-3}$.
Both protocols used carryover with amplitude threshold $10^{-4}$, capped at $50{,}000$ spin strings per sector (TPB) or determinant pairs (GDB), and retained final ExtSQD only if it lowered the best iteration energy.

For both protocols, $D_{\max}$ was set per fragment to the dimension of the original minimum-energy SQD batch before ExtSQD following~\textcite{shajan_molecular_2026}.
Note that the full-pipeline protocol also used this subspace dimension cap during the final ExtSQD. 
This was done because it diagonalizes in GDB (which scales less well than TPB) and we were thus able to diagonalize on a single GPU (NVIDIA A100).
Reference energies were the lower of the published SQD and ExtSQD energies, excluding later implementation reruns.

For conformer-energy reconstruction, spin-summed one- and two-particle reduced density matrices (1- and 2-RDMs) are computed classically from each retained SQD state's determinants and CI coefficients in the cluster orbital basis.
Their contraction with the fragment Hamiltonian is checked against the diagonalization energy.
We use the partitioned-cumulant prescription of~\textcite{shajan_molecular_2026} (Section~2.5): the correlation 1-RDM (relative to HF) and approximate two-body cumulant are projected onto each atomic fragment using the embedding orbitals and overlap matrix.
The approximate cumulant is obtained by subtracting the HF 2-RDM and terms linear in the correlation 1-RDM from the full 2-RDM.
Contractions of the projected correlation 1-RDMs with the Fock matrix and of the projected cumulants with the two-electron integrals give the fragment correlation contributions.
These contributions, including the unchanged FCI terms, are summed and added to the conformer's HF total energy, which includes nuclear repulsion.
This allowed us to reconstruct the conformer energies of~\textcite{shajan_molecular_2026} of $−7354.1372$ Ha (unfolded) and $−7354.2256$ Ha (folded) with a precision of 0.13\,mHa and 0.15\,mHa respectively, prior to replacing the SQD contributions. 
Our initial mean-field calculation of the conformer energies matched the reference values to within 0.8\,nHa.

\section*{Data and Code Availability}
The data are publicly available through the Zenodo record at
\href{https://zenodo.org/records/23286514}{10.5281/zenodo.23286514}.
The release contains molecular metadata and active-space Hamiltonians for 760 chemically
heterogeneous molecules from 16 classes, spanning 20--120 qubits, together with LUCJ and
SqDRIFT measurement data from an IBM Heron r3 processor. In total, it comprises approximately
2.28 billion samples from 1,520 QPU runs and 224 hours of QPU execution, providing an unprecedented
benchmark for developing and comparing configuration-recovery methods. The corresponding
SQD ground-state energies, including classical references and the evaluated recovery and
subspace-identification combinations, are provided in the Supplementary Material.
The Davidson solver is publicly available at:~\url{https://ibm.github.io/sci-solvers/} and described as~\texttt{TorchSCISolver} in~\textcite{golts2026eigensolvers}.

\section*{Acknowledgments}
The authors acknowledge Mario Motta and Abhinav Kandala for constructive feedback and helpful discussions.
F.Z., M.G., and T.L. acknowledge the funding by NCCR Catalysis (grant number 225147), a National Centre of Competence in Research funded by the Swiss National Science Foundation.

\section*{Competing Interests}
M. M., B. P., M. G., A. G., P. J., I. T. and T. L. are listed as inventors of a filed patent by IBM based on the Bayesian ensemble presented in this work (filed on November 04, 2026 and assigned Application Number 19/863011).

\newpage
\printbibliography

 \renewcommand{\thefigure}{S\arabic{figure}}
\setcounter{figure}{0}
 \renewcommand{\thetable}{S\arabic{table}}
\setcounter{table}{0}

\section*{Supplementary Material}

\subsection*{Comparison with prior work on Fe\texorpdfstring{$_4$}{4}S\texorpdfstring{$_4$}{4} and C$_{13}$Cl$_2$ with half-Möbius topology}
\label{sec:si_casestudy_methodology}

The SQD data for this comparison with previously published results were collected independently of the main 760-molecule benchmark as described below.

\paragraph{Fe\texorpdfstring{$_4$}{4}S\texorpdfstring{$_4$}{4}.}
Quantum samples were obtained from an LUCJ circuit representing the molecular ground-state with 72 qubits encoding 36 spatial orbitals with 54 electrons using the \texttt{ibm\_boston} backend with a Heron r3 quantum processor. 
A total of $2$\,M samples were collected.
We note the newer quantum hardware generation compared to the Heron r1 processor employed by \citeauthor{robledo-moreno_chemistry_2025}~\autocite{robledo-moreno_chemistry_2025}, which contributes to a lower energy being obtained at a smaller number of self-consistent S-CORE iterations carried out for the comparison.

\paragraph{C$_{13}$Cl$_2$ with half-Möbius topology.}
Quantum samples were obtained with SqDRIFT circuits on an active space of $32$ electrons in $36$ orbitals, encoded in $72$ qubits, using the \texttt{ibm\_pittsburgh} backend (Heron r3 processor).
The subspace dimension was capped at $d^2 \le 3165^2$ (${\approx}10^7$), consistent with our comparison and the rest of the molecule benchmark~\autocite{piccinelli2026exploring}.

The reference value used for the comparison in \autoref{fig:fe4s4_moebius}\textbf{B} corresponds to the energy obtained for the $72$-qubit implementation at 15 excitations at the same subspace dimension ($d^2 = 3165^2$, $-254.3$\,mHa relative to Hartree--Fock).

\subsection*{Comments on repeated sampling and space compactness}
\label{sec:si_reinholdt}
It has been argued that QSCI faces an intrinsic trade-off between repeatedly rediscovering configurations and producing less compact CI expansions than classical SCI~\autocite{reinholdt_critical_2025}. 
To compare those results with ours, we convert the previously reported determinants per sample (DPS), defined as the number of distinct determinants divided by the total number of samples, to our determinant enrichment factor (DEF). 
For $S$ samples, $V=\binom{n_{\mathrm{orb}}}{N_\alpha}\binom{n_{\mathrm{orb}}}{N_\beta}$ particle-valid determinants and $M=2^{2n_{\mathrm{orb}}}$ unrestricted bitstrings, the conversion is
\[
\mathrm{DEF}=\frac{S\cdot\mathrm{DPS}}{V[1-(1-1/M)^S]}\approx\frac{\mathrm{DPS}}{V/M},
\]
where the approximation holds for $S\ll M$.
For N$_2$ (10 electrons, 22 orbitals), \textcite{reinholdt_critical_2025} reported approximately $1.5\times10^{-4}$ DPS for noise-free LUCJ at $1.5$\,M samples (estimated from their Fig.~3), corresponding to a DEF of $\sim3.8$. Their idealized ground-state sampler achieves $\sim8\times10^{-3}$ DPS, equivalent to a DEF of $\sim200$.
In comparison, our 74-qubit system (ID 220; 52 electrons, 37 orbitals) has a nearly identical fraction of particle-valid bitstrings under uniform sampling ($3.87\times10^{-5}$ versus $3.94\times10^{-5}$ for N$_2$). At the same sampling budget, noisy-hardware LUCJ yields 252 distinct particle-valid determinants ($1.68\times10^{-4}$ DPS; DEF $=4.34$), whereas SqDRIFT yields 1,316 ($8.77\times10^{-4}$ DPS; DEF $=22.67$), an approximately fivefold increase in enrichment over LUCJ.
This cannot be explained by a larger physical space of molecule 220: across nine systems with \(7.4 \cdot 10^{8}\) valid determinants (within $6\,\%$ of N$_2$'s \(6.9 \cdot 10^{8}\)) a median $98\,\%$ of valid LUCJ and $99.8\,\%$ of valid SqDRIFT measurements are distinct.

For larger systems such as 2Fe–2S, where repeated sampling is less severe, QSCI is argued to lose efficiency through reduced CI compactness~\autocite{reinholdt_critical_2025}.
Across five systems matching its \((30e,20o)\) space, however, recovery and subspace identification with \(3165^2\) determinants (only $4.2\,\%$ of the physical space) yield median errors of only \(\sim 10^{-5}\)\,Ha relative to same-budget HCI and \(\sim 2 \cdot 10^{-5}\)\,Ha relative to exact FCI, at $D_\textrm{max}=3165^2$.
This shows that configuration recovery and subspace identification can retain substantial determinant diversity while constructing compact, near-exact CI subspaces.

\FloatBarrier

\begin{figure}[!ht]
    \centering
    \includegraphics[width=\linewidth]{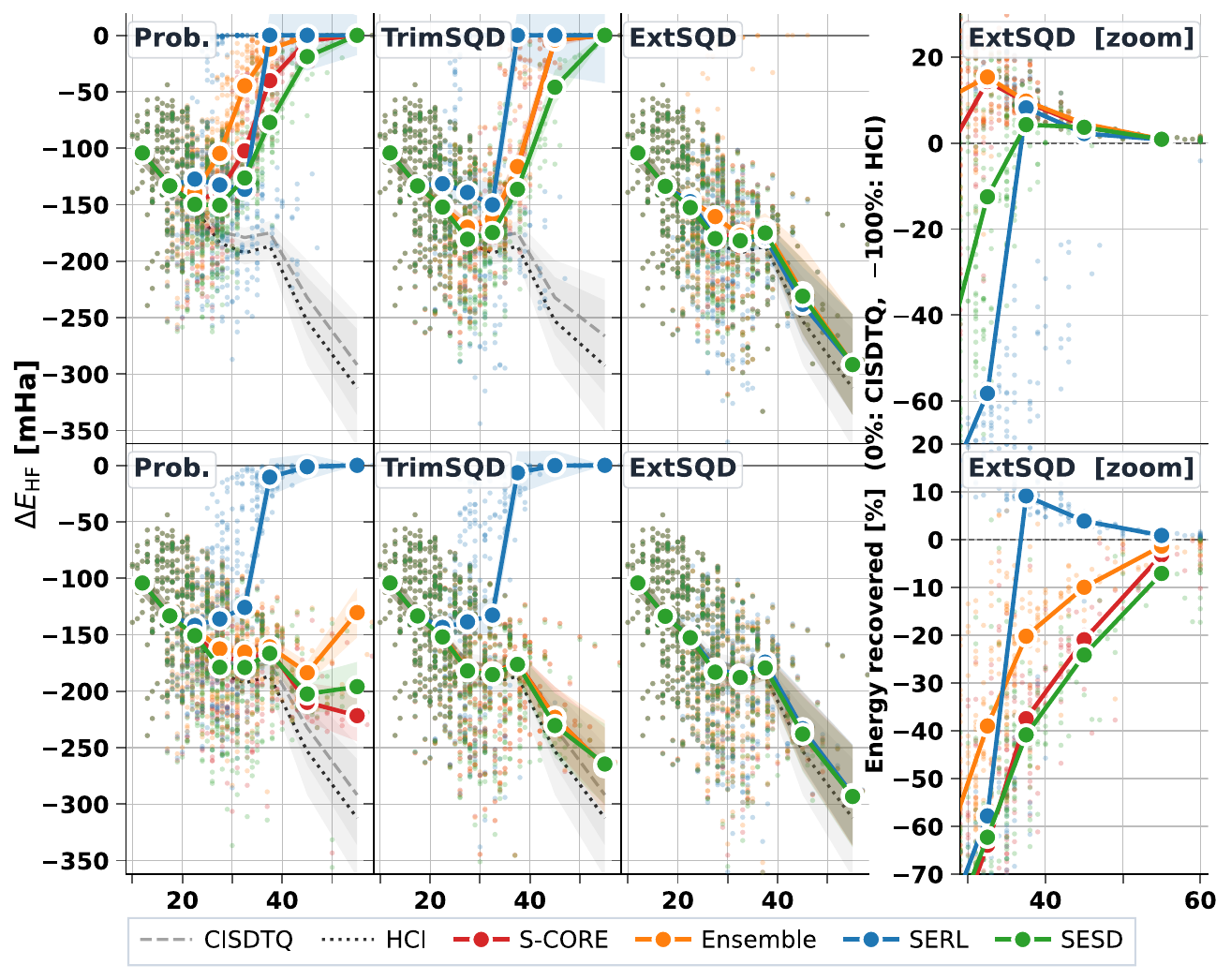}
    \caption{
     Energy relative to HF as a function of system size for all recovery and subspace-identification combinations, with LUCJ above and SqDRIFT below.
     Lines are orbital-bin medians and bands are $95\,\%$ confidence intervals of the bootstrapped medians.
     The right-hand ExtSQD views rescale each molecule between CISDTQ ($0\,\%$) and HCI ($-100\,\%$).
    }
    \label{fig:ext_maingrid}
\end{figure}


\begin{figure}[!ht]
    \centering
    \includegraphics[width=\linewidth]{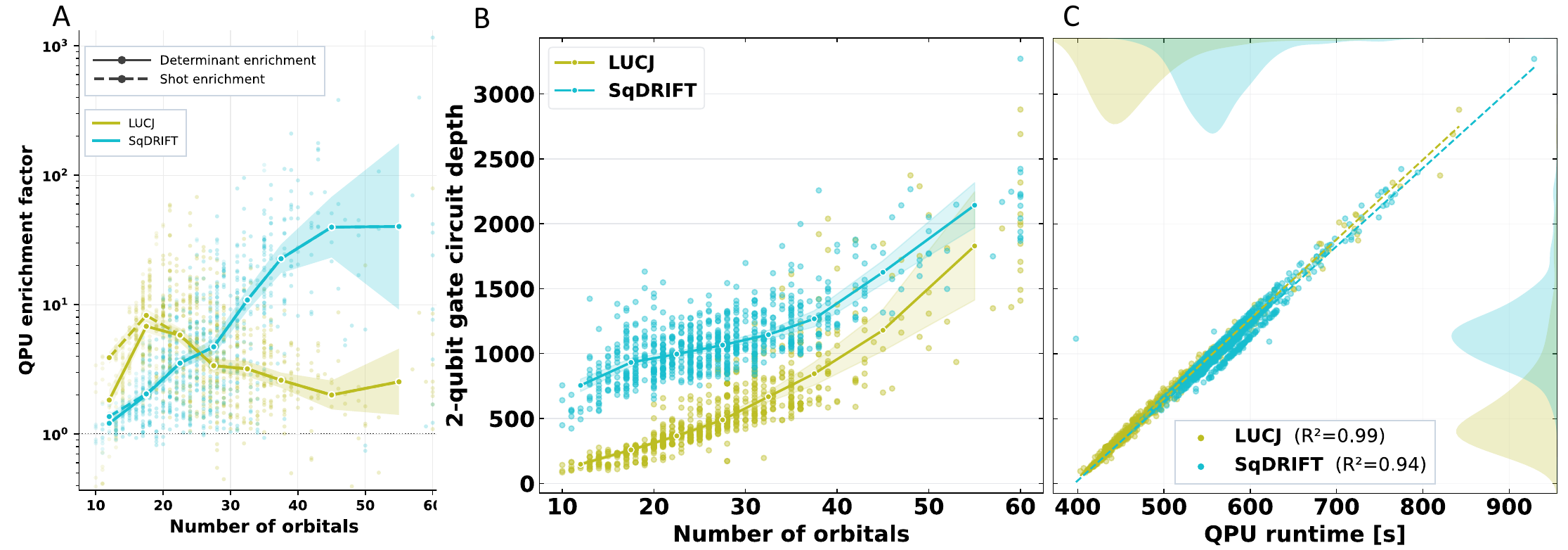}
    \caption{
    \textbf{Quantum sampling experiment statistics for LUCJ and SqDRIFT runs on the Heron r3 processor.}
    \textbf{A}: Comparison of our proposed determinant enrichment factor with a naive sample enrichment factor~\autocite{barroca2026scaling} showing how they coincide in high-dimensional space due to severe undersampling.
    \textbf{B}: Depth scaling as a function of the molecular system size.
    Lines show average and $95\,\%$ confidence interval after grouping into buckets of 5 orbitals between 10 and 40 orbitals and 10 orbitals thereafter (to compensate for the smaller sample size).
    \textbf{C}: Apart from a few individual experiments, QPU runtime is directly proportional to the 2-qubit gate depth for both LUCJ and SqDRIFT ansätze.
    One outlier (LUCJ with depth of $5$K) lies outside the visible area of both plots but has been included in the fits.
    }
    \label{fig:si_depth}
\end{figure}

\begin{figure}[!ht]
    \centering
     \includegraphics[width=0.7\linewidth]{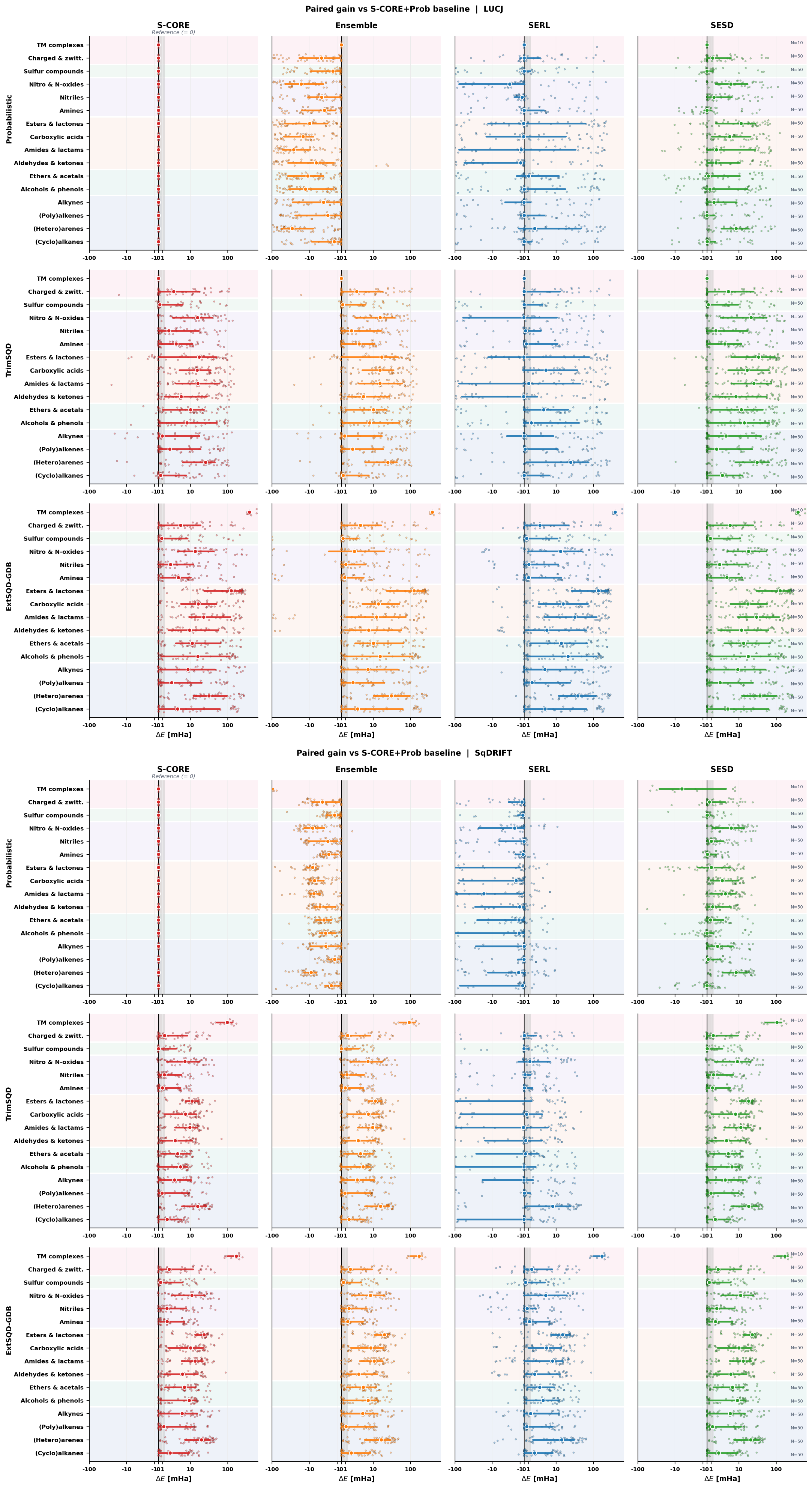}

    \caption{
    Ground-state energy improvement over S-CORE with probabilistic subsampling, shown for each (recovery, configuration-selection) tuple for both LUCJ (top) and SqDRIFT (bottom) ansätze.
    Results from all $N=760$ molecules are shown and aggregated per chemical family.
    }
    \label{fig:si_perf_chemistry_classes}
\end{figure}

\begin{figure}[!ht]
    \centering
    \includegraphics[width=0.9\linewidth]{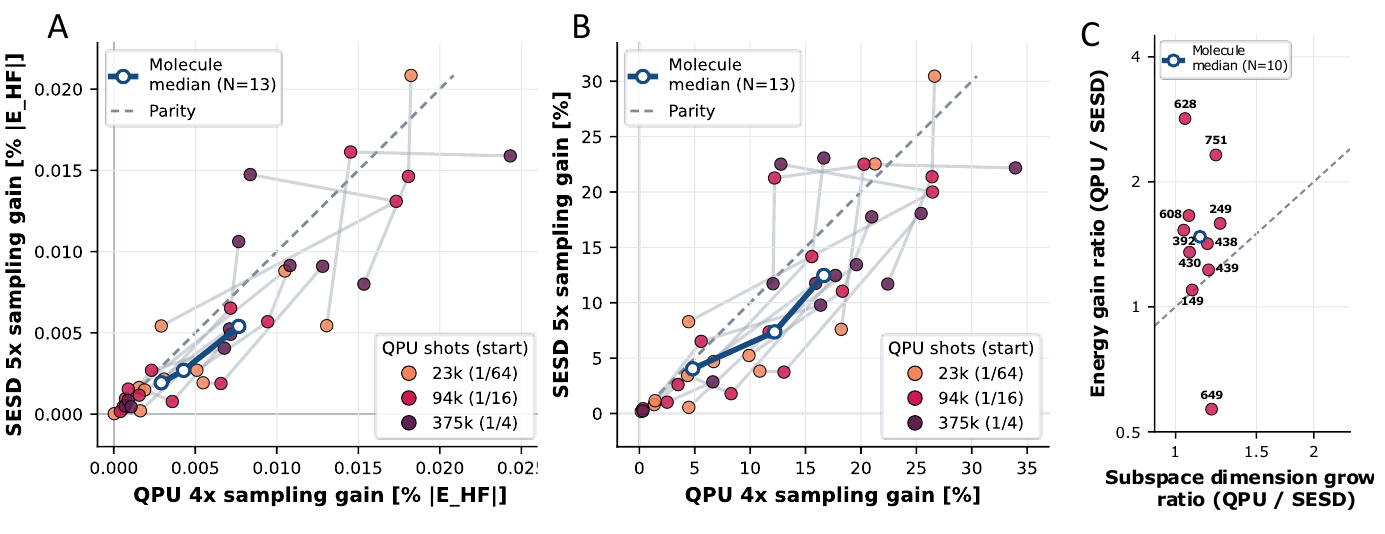}
    \caption{
    \textbf{A},\textbf{B}: Comparison of gains obtained by longer QPU sampling versus higher determinant sampling by SESD configuration recovery.
    These plots are variants of~\autoref{fig:sampling_ablation}\textbf{D} confirming that QPU sampling yields slightly larger improvements than AI sampling also in terms of  relative improvement to the Hartree--Fock energy (\textbf{A}) or the percentage of the correlation energy between Hartree--Fock ($0\,\%$) and the HCI reference ($100\,\%$; \textbf{B}).
    \textbf{C}: QPU determinants outweigh AI determinants. Ratio of the same QPU-to-SESD energy gains against the ratio of their net increases in subspace dimension. The dashed line denotes equal energy gain per added dimension. Per molecule, averages across the same three starting budgets as in~\autoref{fig:sampling_ablation}\textbf{D} are shown.
    }
    \label{fig:si_qpu_ai_sampling}    
\end{figure}

\begin{figure}[!ht]
    \centering
    \includegraphics[width=0.5\linewidth]{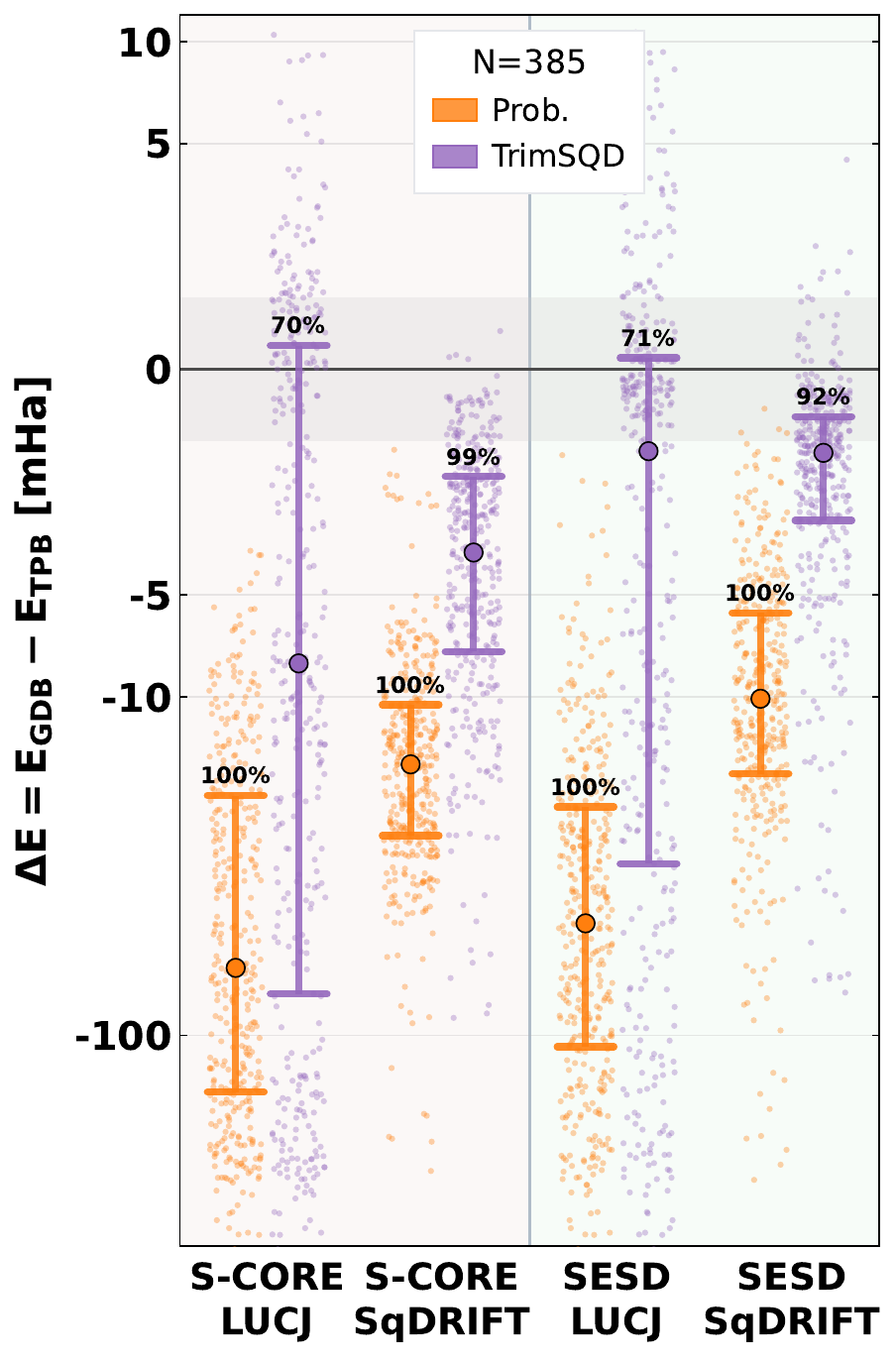}
    \caption{
        Paired energy gain from ExtSQD-GDB over probabilistic or TrimSQD TPB selection for S-CORE and SESD on molecules from~\autoref{fig:maingrid}\textbf{C} and \textbf{E}.
    Points show individual molecules, bars the median and interquartile range, and percentages the fraction improved; the energy axis is symmetric-logarithmic.
    }
    \label{fig:si_gdb_tpb}
\end{figure}

\begin{figure}[!ht]
    \centering
    \includegraphics[width=1\linewidth]{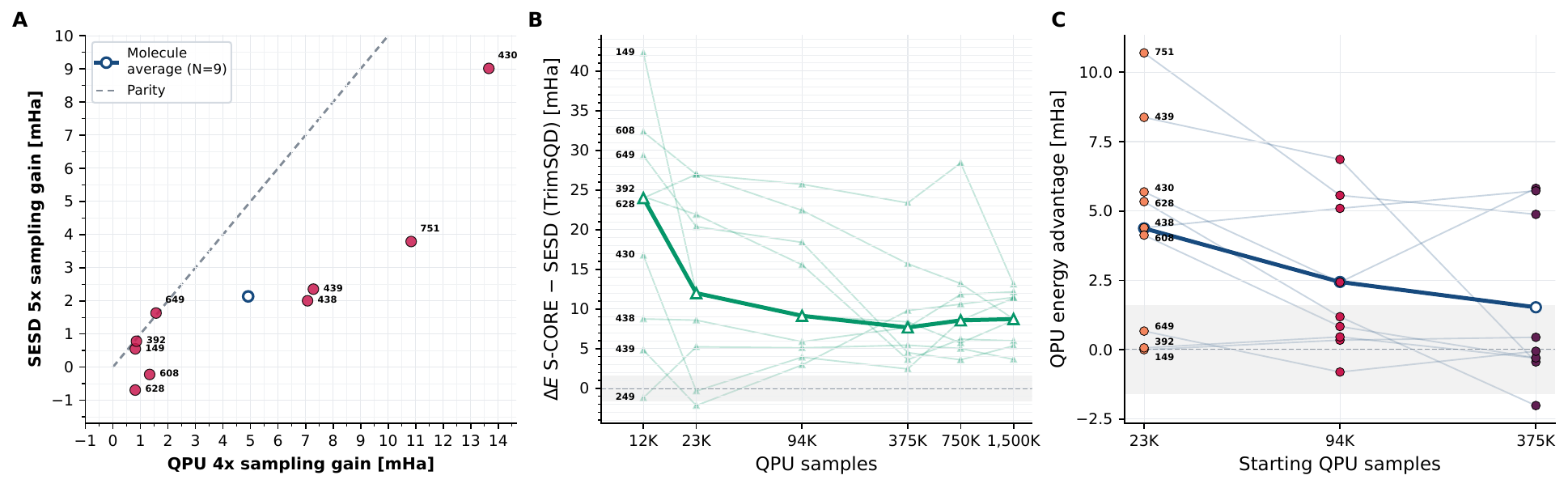}
    \caption{
    \textbf{Subsampling ablation at fixed subspace dimension of $\boldsymbol{D_\textrm{max}=3165^2}$ with TrimSQD subspace identification}.
    SqDRIFT results for molecules with $>25$ orbitals.
    \textbf{A} The equivalent of~\autoref{fig:sampling_ablation}\textbf{D} with TrimSQD subspace identification. 
    Each point averages the three per-molecule energy gain values, starting from an initial sampling budget of $1/64$ ($23$\,K), $1/16$ ($94$\,K) and $1/4$ ($375$\,K) samples after configuration recovery via SESD with one determinant per sample.
    \textbf{B} Energy advantage of SESD over S-CORE at equal sampling budgets, using TrimSQD subspace identification for both.
    The advantage remains consistently above $5$\,mHa.
    Thin curves show individual molecules and the thick curve their median.
    \textbf{C} Energy advantage in prolonged QPU sampling over prolonged SESD sampling.
    Starting from three sampling budgets, the y-axis shows the energy obtained with $5\times$ more SESD-generated determinants per sample minus that obtained with $4\times$ more QPU samples.
    Positive values indicate higher effectiveness of QPU samples.
    Thin curves show individual molecules and the thick curve their mean. 
    Shading indicates chemical accuracy and numeric labels identify molecules.
    }
    \label{fig:si_sampling_trim}
\end{figure}

\begin{figure}[!ht]
    \centering
    \includegraphics[width=0.9\linewidth]{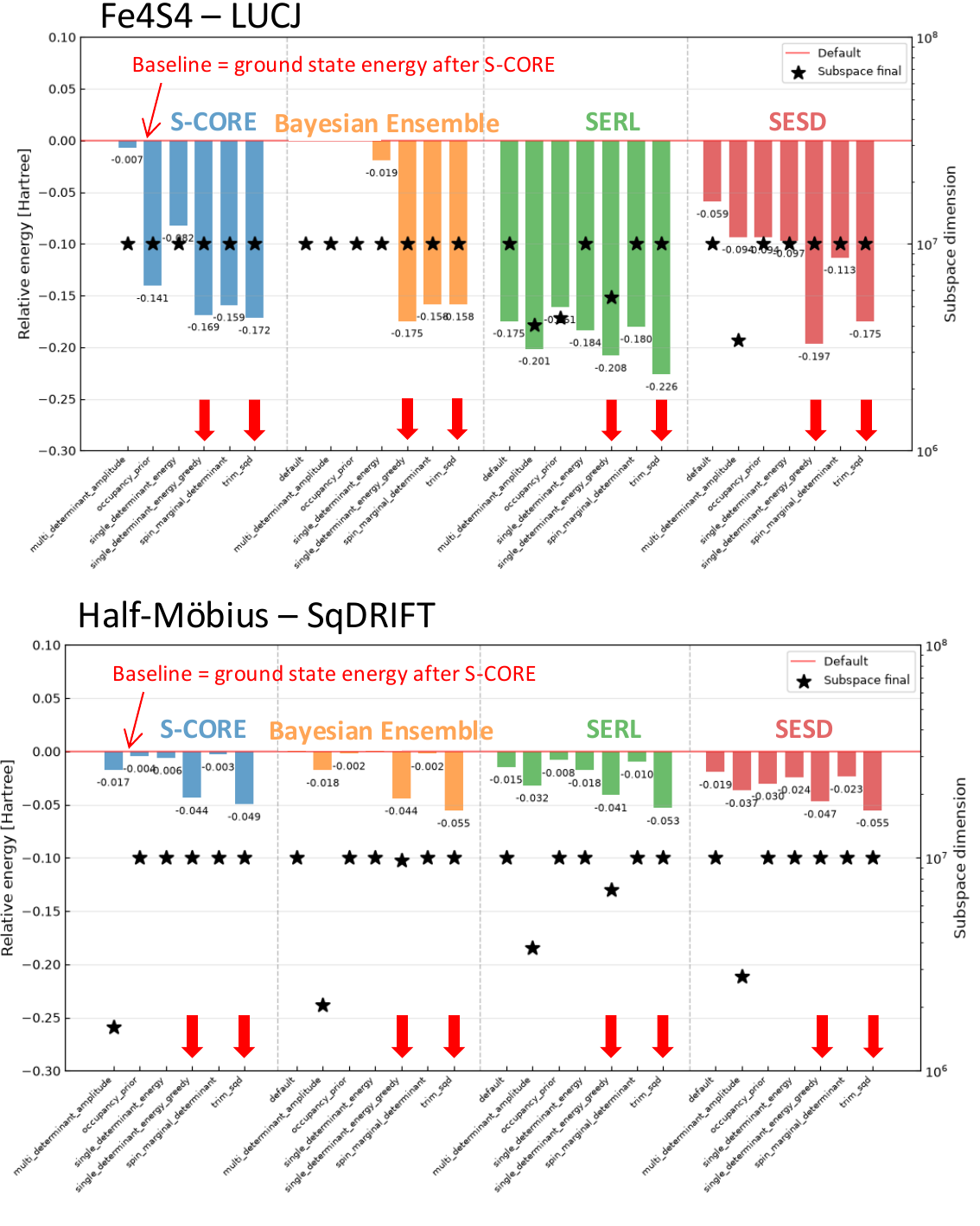}
\caption{
\textbf{Comparison of subspace-identification methods for Fe$_4$S$_4$ and half-Möbius.}
\textbf{A}: Fe$_4$S$_4$ with the LUCJ ansatz. \textbf{B}: Half-Möbius with the SqDRIFT
ansatz. For each recovery method (S-CORE, Bayesian ensemble, SERL, and SESD), bars show
the ground-state energy difference in Hartree obtained with the indicated subspace-identification
method relative to the default S-CORE result (red zero line); negative values denote lower
energies. Black stars report the final diagonalization-subspace dimension on the logarithmic
right axis.
}
    \label{fig:si_subsampling_ablation}
\end{figure}

\begin{figure}[!ht]
    \centering
    \includegraphics[width=0.5\linewidth]{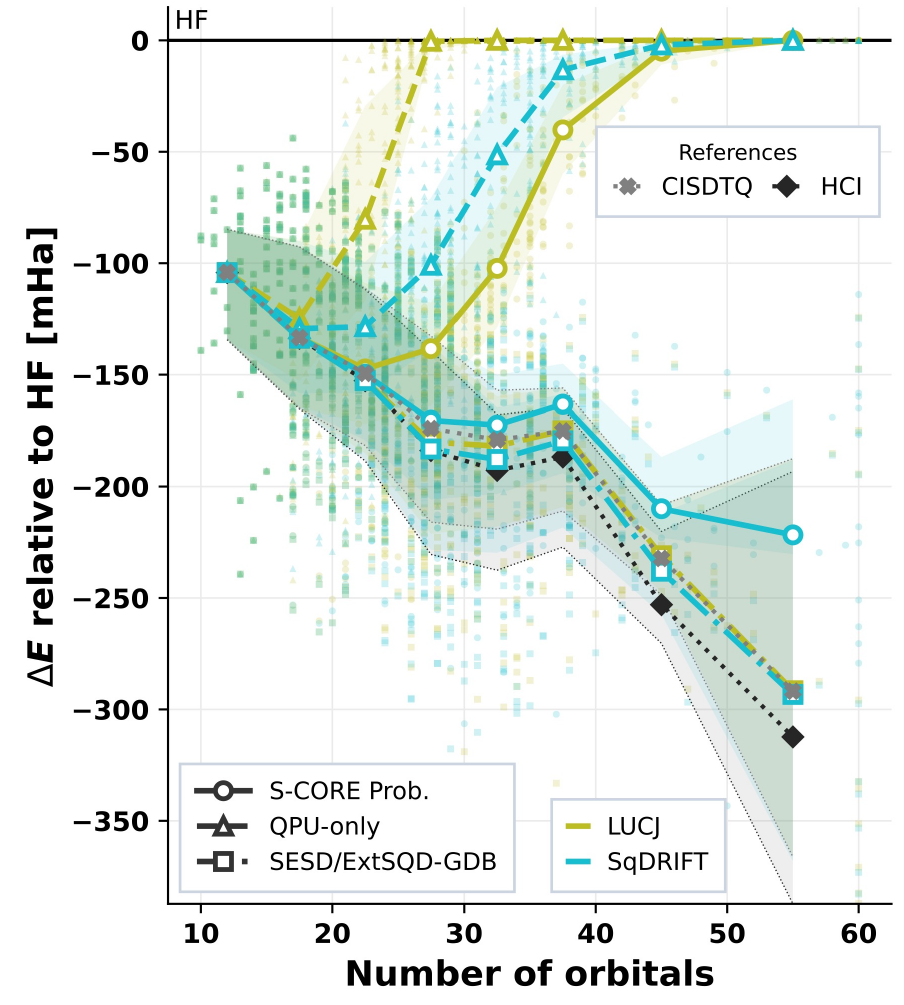}
    \caption{
    Performance comparison of LUCJ and SqDRIFT ansätze as a function of the system complexity measured by the electronic energy improvement over the HF energy.
    $20$ individual points at $>40$ orbitals are not shown but still used for the fitting line. 
    The confidence band shows the inter-quartile range.
    }
    \label{fig:si_ansatz_perf_hf}
\end{figure}

\end{document}